\documentclass[twocolumn]{aastex7}

\newcommand{\msun}{M_{\odot}}
\newcommand{\kms}{\,{\rm km\,s^{-1}}}
\newcommand{\ergs}{\,{\rm erg\,s^{-1}}}
\newcommand{\tqn}{t_{\rm QN}}
\newcommand{\tns}{t_{\rm NS,SpD}}
\newcommand{\ths}{t_{\rm HS,SpD}}
\newcommand{\Ens}{E_{\rm NS,SpD}}
\newcommand{\Ehs}{E_{\rm HS,SpD}}
\newcommand{\Lns}{L_{\rm NS,SpD}}
\newcommand{\Lhs}{L_{\rm HS,SpD}}

\begin{document}

\title{Magnetars born late: a common mechanism for double-peaked stripped-envelope supernovae}

\author{Rachid Ouyed}
\affiliation{Department of Physics and Astronomy, University of Calgary, 2500 University Drive NW, Calgary, AB T2N 1N4, Canada}
\email{rouyed@ucalgary.ca}

\begin{abstract}
A few stripped-envelope supernovae (SNe) show two peaks, weeks to months apart. A double nickel distribution, circumstellar interaction, and fallback accretion do not account for the group; a central engine that strengthens months later has been invoked for individual events, but no cause for such a strengthening is known. We propose a physical cause and a unifying mechanism: the delayed conversion of a massive neutron star (NS; $M_{\rm NS}>2\,\msun$) to a highly magnetized hybrid star (HS), a QCD magnetar, whose surface field is set by the size of its ferromagnetic quark core (core field $\sim10^{17}$~G). NS spin-down and/or nickel power the first peak; HS spin-down powers the second. With the conversion as the only change, the model reproduces the light curves of the double-peaked SN~2021uvy, SN~2022hgk, SN~2023aew, SN~2020fvm, SN~2019cad, SN~2022xxf, SN~2005bf, SN~2021pkd, and SN~2023plg; SN~2022xxf alone needs circumstellar interaction at its second maximum, and only $\sim0.01\,\msun$ of circumstellar material. The fits place the conversion about one to four months after the explosion. We attribute this delay to a NS born just below the central density at which its core converts at once: the star reaches that density as it spins down or, if it rotates slowly, waits for quark matter to nucleate. Few NSs are born that close to this density, which makes such events rare. The delays would then constrain the nucleation of quark matter, and the fields of the QCD magnetars would constrain the ferromagnetic phase and how far above the deconfinement density the conversion takes place.
\end{abstract}


\section{Introduction} \label{sec:intro}

Most stripped-envelope supernovae (SNe) rise to a single maximum set by the diffusion of heat through the ejecta. A few do not. Their light curves show two peaks of comparable width, separated by a minimum, with the second comparable to the first or brighter. \citet{Sharma2025} compiled twelve double-peaked stripped-envelope SNe, most of them from the Zwicky Transient Facility (ZTF), and concluded that no single powering mechanism accounts for the group.

Radioactive nickel placed in two zones, an outer one that leaks out early and an inner one that diffuses out late, does give two maxima \citep{Bersten2013,Orellana2022}. Such a distribution has been invoked for several events \citep{Folatelli2006,Taddia2018}, and for SN~2019cad with $0.04\,\msun$ outside and $0.3\,\msun$ inside \citep{Gutierrez2021}. Because all the nickel is made in the explosion, however, the mass needed grows with the luminosity of the second peak, and for the luminous events it becomes unreasonable \citep{Sharma2025}; for SN~2019stc a nickel-powered first peak alone would already be extreme \citep{Gomez2021}. Circumstellar interaction is the usual alternative. It is invoked where the ejecta run into hydrogen-rich shells \citep{Sollerman2020,Tartaglia2021}, it is supported in SN~2022xxf by narrow emission lines \citep{Kuncarayakti2023}, and it has been proposed for SN~2023aew \citep{Sharma2024} and SN~2020fvm \citep{Chen2023a}. \citet{Kangas2024} found it difficult to hide in SN~2023aew, considered accretion onto the compact remnant, and noted that a central engine could power the second peak of that event only if its onset were delayed by months.

The case for an engine is strongest among the hydrogen-poor superluminous supernovae (SLSNe-I). Bumps and undulations after maximum are common in them \citep{Hosseinzadeh2022,Chen2023b}, the smooth magnetar model cannot describe some of the SLSNe-I of the Dark Energy Survey \citep{Angus2019}, and \citet{Farah2026} attributed the undulations of decreasing period in SN~2024afav to the precession of a disk around a central magnetar, which they take as direct evidence that a magnetar powers that event. \citet{Moriya2022} showed that a temporary increase, by a factor of 2--3, of the fraction of the spin-down power that is thermalized can produce bumps, and \citet{Chugai2022} argued, against interaction, that the post-maximum bump of SN~2019stc requires the dipole field of the magnetar to be amplified by a factor 2.8 at an age of about 90~days. In both studies the change is imposed. Among the ordinary events, \citet{Maeda2007} proposed a magnetar for SN~2005bf, because its luminosity at 270~days allows far less nickel than its main peak requires. A magnetar engine is thus favored in at least some events, but nothing in a neutron star (NS) of fixed structure makes its field rise months after it formed.

Here we examine a physical cause. If a massive NS is born with a central density above that of quark deconfinement, $\rho_{\rm dec}$, but with its core still hadronic, the core can convert to quark matter (made of up and down quarks) some time after the star is born. The star that results, a hybrid star (HS) with a quark core, carries a surface dipole field that is set by the core and not by the field with which the NS was born; we refer to it as a QCD magnetar \citep{Ouyed2025,Ouyed2026a,Ouyed2026b,Ouyed2026c,Ouyed2026d,Ouyed2026e}. It is, in effect, a magnetar born weeks to months after the SN. The conversion happens once, at a time set by the NS and not by the SN explosion, and from then on the ejecta are heated by the spin-down of the QCD magnetar. 

That the spin-down of a newly born NS can power a SN was proposed by \citet{Ostriker1971}; it was invoked for SN~2005bf by \citet{Maeda2007}, and the light curves of SNe heated by a magnetar were worked out by \citet{Kasen2010} and \citet{Woosley2010}.
The spin-down of the compact star left by a conversion was, to our knowledge, first used as a power source for SNe in a model of luminous Type~Ia SNe \citep{Ouyed2013,Ouyed2014}, for the quark star left by a quark nova (QN), with a field of $10^{14}$ to $10^{15}$~G attributed to the ferromagnetism of quark matter (see Section~\ref{sec:qcd} below). There the conversion was complete, to quark matter made of up, down and strange quarks; in the QCD magnetar model it is confined to the core, which converts to up and down quark matter and leaves a HS. We applied this latter picture, with additional ingredients, to SN~2023aew \citep{Ouyed2025}. Here we test whether the conversion alone, with nothing else changed, reproduces nine double-peaked events, and examine what sets the delay between the SN and the conversion.

Section~\ref{sec:model} describes the model, Section~\ref{sec:data} the sample and the data, and Section~\ref{sec:results} the fits. Section~\ref{sec:delay} examines what sets the delay: the NS is born with its core above the deconfinement density but still hadronic, and it converts late either because its spin-down raises the central density or because quark matter takes time to nucleate; we ask what each implies for the nine events. Section~\ref{sec:discussion} discusses the degeneracies and limitations of the fits, the ejecta of the conversion, and the consequences for fast radio bursts and for the nucleation of quark matter, and Section~\ref{sec:conclusion} concludes. The light-curve calculation and the fitting procedure, the fits to the individual bands, the temperatures and radii derived from the photometry, the nickel masses, the relation between the quark core and the mass of the NS, and a test of whether one star powers both peaks are given in Appendices~A to F.

\section{The model} \label{sec:model}

The SN leaves ejecta of mass $M_{\rm ej}$ expanding at $v_{\rm ej}$, a mass $M_{\rm Ni}$ of $^{56}$Ni, and a NS of period $P_{\rm NS}$ and surface dipole field $B_{\rm NS}$. Hereafter, quantities of the NS carry the subscript ``NS,SpD'' and those of the HS the subscript ``HS,SpD''.  Dimensionless quantities are defined as $f_x = f/10^x$ with quantities in cgs units.

\subsection{Hybrid stars and QCD magnetars} \label{sec:qcd}

At the densities reached in the cores of the most massive NSs, a few times the nuclear saturation density, hadronic matter is expected to give way to deconfined quark matter. A star with a quark core inside a hadronic envelope is a hybrid star \citep{Glendenning1997,Weber2005}, and the masses, radii and tidal deformabilities now measured are consistent with quark cores in NSs of about $2\,\msun$ \citep{Annala2020}. Independently, it has long been argued that quark matter can be a ferromagnet \citep{Tatsumi2000,Iwazaki2003,Iwazaki2005}, or can otherwise generate and sustain strong ordered fields \citep{Ebert2005,Dvornikov2016,Ferrer2021}.

The QCD magnetar combines the two \citep{Ouyed2025,Ouyed2026b,Ouyed2026c,Ouyed2026d,Ouyed2026e}. A NS of about $2\,\msun$ or more is born with a central density above $\rho_{\rm dec}$, the density above which quark matter is the favored phase. Its core does not convert at birth. It stays hadronic, in a metastable state, until a seed of quark matter forms in it and grows, and what makes the star wait, and for how long, is the subject of Section~\ref{sec:delay}. Once the core has converted it is taken to be a ferromagnet with a field $B_{\rm c}=10^{17}$~G \citep[see][]{Ouyed2025,Ouyed2026b,Ouyed2026c}.

The surface dipole field of the HS is the field of the magnetized core seen from the surface of the star. For a uniformly magnetized core of radius $r_{\rm c}$ in a star of radius $R_{\rm HS}=R_{\rm NS}=$12~km,
\begin{equation}
B_{\rm HS}=B_{\rm c}\left(\frac{r_{\rm c}}{R_{\rm HS}}\right)^{3}\simeq 5.8\times10^{13}~{\rm G}\ B_{\rm c,17}\,r_{\rm c,5}^{3}, \label{eq:bhs}
\end{equation}
with $B_{\rm c,17}$ the core field in units of $10^{17}$~G and $r_{\rm c,5}$ the core radius in kilometers, so that cores of 1 to 3~km give $6\times10^{13}$ to $1.6\times10^{15}$~G.

The NS is born with a fossil field $B_{\rm NS}$, inherited from its progenitor or generated at its birth; a NS whose fossil field is of magnetar strength is the classical magnetar, which we call a fossil magnetar \citep{Ouyed2026b}. The fossil field threads the hadronic envelope and survives the conversion. The conversion therefore changes the surface field only if the field of the core exceeds the fossil field, $B_{\rm HS}>B_{\rm NS}$, that is, if
\begin{equation}
r_{\rm c}>0.9~{\rm km}\ \left(\frac{B_{\rm NS}}{B_{\rm QED}}\right)^{1/3} B_{\rm c,17}^{-1/3}, \label{eq:rcmin}
\end{equation}
where $B_{\rm QED}=4.4\times10^{13}$~G is the quantum critical field. A smaller core gives a HS surface field weaker than the fossil field, and the spin-down is unchanged.

Because the strong field of a QCD magnetar resides in its core, the star can be active as an anomalous X-ray pulsar or a soft gamma repeater even when its surface dipole is below $B_{\rm QED}$, as in SGR~0418+5729 \citep{Rea2010}: in the model of \citet{Ouyed2026b} the bursts originate at the interface between the quark core and the hadronic envelope, and the decay of a dipole that was once stronger \citep{Turolla2011} is not required.

The conversion is also expected to eject the outermost layers of the NS \citep{Keranen2005}, which in isolation would give a luminous fast blue optical transient \citep[LFBOT;][]{Ouyed2026a}; we neglect these ejecta in the fits (Section~\ref{sec:ejecta}).

\subsection{Two spin-down phases} \label{sec:two}

For a moment of inertia of $1.8\times10^{45}$~g~cm$^2$, appropriate to a star of $2\,\msun$, 
the NS has a rotational energy and a spin-down time \citep{Kasen2010}
\begin{eqnarray}
\Ens&\simeq&3.6\times10^{52}~{\rm erg}\ P_{\rm NS,-3}^{-2},\nonumber\\
\tns&\simeq&4.75~{\rm d}\ P_{\rm NS,-3}^{2}\,B_{\rm NS,14}^{-2}, \label{eq:tns}
\end{eqnarray}
where $P_{\rm NS,-3}$ is the period in milliseconds, 
and heats the ejecta at the rate
\begin{eqnarray}
\Lns(t)&=&\frac{\Ens}{\tns}\left(1+\frac{t}{\tns}\right)^{-2}\nonumber\\
&\simeq&8.8\times10^{46}\ergs\ B_{\rm NS,14}^{2}P_{\rm NS,-3}^{-4}\nonumber\\
&&\times\left(1+\frac{t}{\tns}\right)^{-2}. \label{eq:sd}
\end{eqnarray}

At a time $\tqn$ after the explosion the core converts. The rotation is continuous through the conversion, and the period does not jump: the HS starts with the period $P_{\rm HS}$ that the NS has reached by then, and with the rotational energy that is left,
\begin{eqnarray}
P_{\rm HS}&=&P_{\rm NS}\left(1+\frac{\tqn}{\tns}\right)^{1/2},\nonumber\\
\Ehs&=&\Ens\left(1+\frac{\tqn}{\tns}\right)^{-1}. \label{eq:phs}
\end{eqnarray}
From then on Equations~(\ref{eq:tns}) and (\ref{eq:sd}) apply with $P_{\rm HS}$, $B_{\rm HS}$ and the time since the conversion: $\ths\simeq4.75{\rm~d}\,P_{\rm HS,-3}^{2}B_{\rm HS,14}^{-2}$ and $\Lhs(t)=(\Ehs/\ths)[1+(t-\tqn)/\ths]^{-2}$. After the conversion the surface field is the larger of $B_{\rm HS}$ and $B_{\rm NS}$. For $B_{\rm HS}>B_{\rm NS}$ the power therefore changes at $\tqn$ by the factor
\begin{equation}
\frac{\Lhs(\tqn)}{\Lns(\tqn)}=\left(\frac{B_{\rm HS}}{B_{\rm NS}}\right)^{2}. \label{eq:jump}
\end{equation}
Nothing else changes: the ejecta mass, speed and opacity, and the leakage of the spin-down power, are the same before and after.

If the core is too small to satisfy Equation~(\ref{eq:rcmin}), the fossil field continues to control the spin-down, the power does not change at $\tqn$, and the SN remains single-peaked. We call this a hidden conversion; such an event would not be in our sample. The fits accordingly take $B_{\rm HS}\ge B_{\rm NS}$.

\subsection{The time of the conversion} \label{sec:time}

We treat the time of the conversion in two ways:
\begin{itemize}
\item \emph{$\tqn$ free.} The fit is allowed to place the conversion wherever the data require it. The data place it well, because the second rise marks it. We fit it and do not read it off the light curve by eye for two reasons: the engine switches on before the light curve turns up, since the light takes time to diffuse out of the ejecta, and $\tqn$ is counted from the explosion, whose date is itself fitted because the first detection comes some days later.
\item \emph{$\tqn$ tied.} The conversion time is tied to the spin-down time of the NS,
\begin{equation}
\tqn\simeq\tns. \label{eq:tie}
\end{equation}
The fit still places the conversion where the light curve requires it, but the field of the NS is then no longer free: it follows from the period and the conversion time (Equation~(\ref{eq:btied}) below). This tests whether a conversion after one spin-down time agrees with the data (Section~\ref{sec:tie}).
\end{itemize}
Equation~(\ref{eq:tie}) is the relation adopted in \citet{Ouyed2026b,Ouyed2026e}, in which the pressure rise that ends the metastable state comes from the loss of angular momentum \citep[see also][]{Staff2006}, so that the conversion follows the birth of the NS by about one spin-down time. For a radio pulsar that time is thousands to tens of millions of years, and the HSs formed that late are, in \citet{Ouyed2026e}, the sources of fast radio bursts (FRBs). For a NS born with a period of a few milliseconds and a field near $10^{14}$~G it is weeks to months, 119~days at 5~ms, and the conversion takes place while the SN ejecta are still opaque enough to reprocess the spin-down power of the HS. 

Equation~(\ref{eq:tie}) removes one free parameter: the onset of the second peak gives $\tqn$, and setting $\tns=\tqn$ in Equation~(\ref{eq:tns}) then fixes the field of the NS for each period,
\begin{equation}
B_{\rm NS}=10^{14}~{\rm G}\ \left(\frac{P_{\rm NS}}{5~{\rm ms}}\right)\left(\frac{119~{\rm d}}{\tqn}\right)^{1/2}. \label{eq:btied}
\end{equation}
The field of the HS remains free, through the core radius. By Equation~(\ref{eq:phs}) the star then converts with $\sqrt{2}$ times its birth period and with half of its rotational energy left for the second peak.

The light curve is computed with the one-zone diffusion solution for centrally heated, homologously expanding ejecta \citep{Arnett1982,Chatzopoulos2012}, with heating by the spin-down power and by the decay of $^{56}$Ni and $^{56}$Co, and with leakage of the spin-down power \citep{Wang2015}. The calculation, the free parameters and their ranges, and the fitting procedure are described in Appendix~\ref{app:fit}.

\section{Sample and data} \label{sec:data}

We start from the twelve double-peaked stripped-envelope SNe of \citet{Sharma2025} and retain those that have two distinct peaks, each several weeks wide, public photometry covering both, and no hydrogen-rich circumstellar interaction. We model seven of them: SN~2021uvy, SN~2022hgk, SN~2019cad, SN~2023aew, SN~2022xxf, SN~2021pkd and SN~2023plg. Four are set aside because another mechanism has been identified: SN~2018ijp and SN~2019oys interact with hydrogen-rich circumstellar shells \citep{Tartaglia2021,Sollerman2020}, the first peak of SN~2020acct is a brief episode of interaction, and the second peak of SN~2022jli shows a 12.4-day periodicity attributed to accretion in a binary \citep[see][and references therein]{Sharma2025}. SN~2019stc \citep{Gomez2021}, a transitional object between the ordinary and the superluminous events, will be the subject of a separate paper. Two of the seven do not fully meet these conditions and are included as limiting cases: SN~2023plg resembles SN~2023aew, and only limits are available for its first peak \citep{Sharma2025}; SN~2021pkd has the closest pair of peaks of that sample, 19 rest-frame days apart. To the seven we add two events. SN~2020fvm is a SLSN-I with two peaks \citep{Chen2023a} separated by a shallow minimum, about 0.1~dex in luminosity. SN~2005bf is the prototype of the double-peaked stripped-envelope SNe \citep{Tominaga2005,Folatelli2006}: an early maximum is followed by a brighter main maximum about 40~days after the explosion \citep{Maeda2007}.

The nine events are listed in Table~\ref{tab:sample}. Seven are of ordinary luminosity, SN~2021uvy is luminous, and SN~2020fvm is superluminous; we use ``stripped-envelope'' in the broad sense of hydrogen-poor. SN~2023aew showed hydrogen at its first peak and the spectrum of a Type~Ic SN at its second \citep{Kangas2024,Sharma2024}.

\begin{table}
\caption{The sample and the quantities held fixed in the fits. \label{tab:sample}}
\begin{center}
\footnotesize
\begin{tabular}{lccccc}
\hline
Event & Type & $z$ & $E(B-V)$ & $v_{\rm ej}$ & Ref. \\
 & & & (mag) & ($\kms$) & \\
\hline
SN 2021uvy & Ib & 0.0944 & 0.058 & 8,000 & 1 \\
SN 2020fvm & SLSN-I & 0.2428 & 0.013 & 6,600 & 2 \\
SN 2022hgk & Ib/c & 0.0335 & 0.03 & 10,000 & 1 \\
SN 2019cad & Ic & 0.0267 & 0.015 & 7,000 & 3 \\
SN 2023aew & IIb/Ic & 0.0250 & 0.034 & 6,500 & 4 \\
SN 2022xxf & Ic-BL & 0.0037 & 0.80 & 14,000 & 5 \\
SN 2005bf & Ib & 0.0183 & 0.045 & 8,000 & 6 \\
SN 2021pkd & Ib & 0.0398 & 0.04 & 9,000 & 1 \\
SN 2023plg & Ib/c & 0.0270 & 0.06 & 6,500 & 1 \\
\hline
\end{tabular}
\end{center}
\tablecomments{$E(B-V)$ is the total (Galactic plus host) value adopted. Sources: (1) \citet{Sharma2025}; (2) \citet{Chen2023a,Chen2023b}; (3) \citet{Gutierrez2021}; (4) \citet{Kangas2024}; (5) \citet{Kuncarayakti2023}; (6) \citet{Folatelli2006}. The speed of SN~2020fvm is that of the model fits of \citet{Chen2023b}, not a line measurement. SN~2022hgk is spectroscopically similar to SN~2005bf \citep{Sharma2025}. For SN~2023aew we use the photospheric speed at the second peak; lines at the first peak are near 9,000$\kms$. For SN~2019cad the host extinction is taken as zero, the main case of \citet{Gutierrez2021}. For SN~2022xxf the extinction is mostly in the host and uncertain by $\pm0.2$~mag, and the distance is fixed at 20.3~Mpc. For SN~2005bf the distance is fixed at 83.8~Mpc \citep{Folatelli2006}, 5\% more than its redshift gives on the scale used for the other events, and the speed adopted lies within the range of its low-velocity Fe~II speeds, which fall from about 10,000 to 6,000$\kms$. \citet{Sharma2025} give no line speed for SN~2021pkd and SN~2023plg: we adopt 9,000$\kms$ for the first and, for the second, the speed of its analog SN~2023aew. The Galactic values listed by \citet{Sharma2025} for SN~2021uvy and SN~2022hgk are 0.067 and 0.005; with them the luminosities change by less than 0.05~dex.}
\end{table}

The photometry is the public ZTF $g$ and $r$ photometry, except for SN~2020fvm, for which we use the $g$, $r$ and $i$ photometry of \citet{Chen2023a}, and for SN~2005bf, for which we use the $g$, $r$ and $i$ photometry of the Carnegie Supernova Project \citep{Stritzinger2018} as compiled in the Open Supernova Catalog \citep{Guillochon2017}. The quantity fitted is the luminosity. For each epoch we convert the observed $g-r$ color ($g-i$ for SN~2020fvm and SN~2005bf; averaged in bins of six rest-frame days) to a blackbody temperature, and the $r$ magnitude and that temperature to a luminosity; the error combines the photometric error with the luminosity range allowed by the color error (Appendix~\ref{app:fit}). The temperature is thus taken from the data. These are optical blackbody luminosities with no correction for flux outside a blackbody; the peak value we obtain for SN~2019cad, $4.8\times10^{42}\ergs$, is within 10\% of the bolometric peak of \citet{Gutierrez2021}, that for SN~2005bf, $7.7\times10^{42}\ergs$, compares with the lower limit of $6.3\times10^{42}\ergs$ of \citet{Folatelli2006}, and that for the second peak of SN~2023plg, $6.1\times10^{42}\ergs$, with the $(6.7\pm0.4)\times10^{42}\ergs$ of \citet{Sharma2025}. We fit the luminosity, and not the magnitudes in the individual bands, because the model predicts the rate at which the ejecta are heated and not their spectrum; the fits to the individual bands are given in Appendix~\ref{app:bands}.

Several limitations of the data bear on the results. ZTF began to observe SN~2023aew 14~days after its first maximum, which is known from TESS \citep{Kangas2024}, so the first peak of that event enters the fit only through its decline. SN~2022xxf has no $g$ photometry before day 27, a large and uncertain extinction, and a single ZTF epoch between days 67 and 94, where its second maximum falls, so its luminosity is uncertain by about 0.2~dex and the top of its second peak is poorly sampled. SN~2019cad has only 26 ZTF epochs, which give 19 luminosity points. SN~2021pkd has 21 luminosity points, eight of them after the conversion, and its second maximum stands only 0.17~dex above the minimum that precedes it. SN~2023plg was first detected at or after its first maximum, with no earlier observation to limit the date of its explosion, and has no $g$ photometry before day 59: the 19 luminosity points of its first peak rest on the $r$ band and on the temperature of its first measured $g-r$ color, near day 61, about 4,100~K, so the first peak of that event is an assumption more than a measurement. SN~2005bf has no photometry between days 16.6 and 21.5, where its second rise begins, and its early maximum, distinct in the $g$ band, appears in the luminosity as a shoulder and not as a peak followed by a minimum.

\begin{figure*}
\begin{center}
\includegraphics[width=0.98\textwidth]{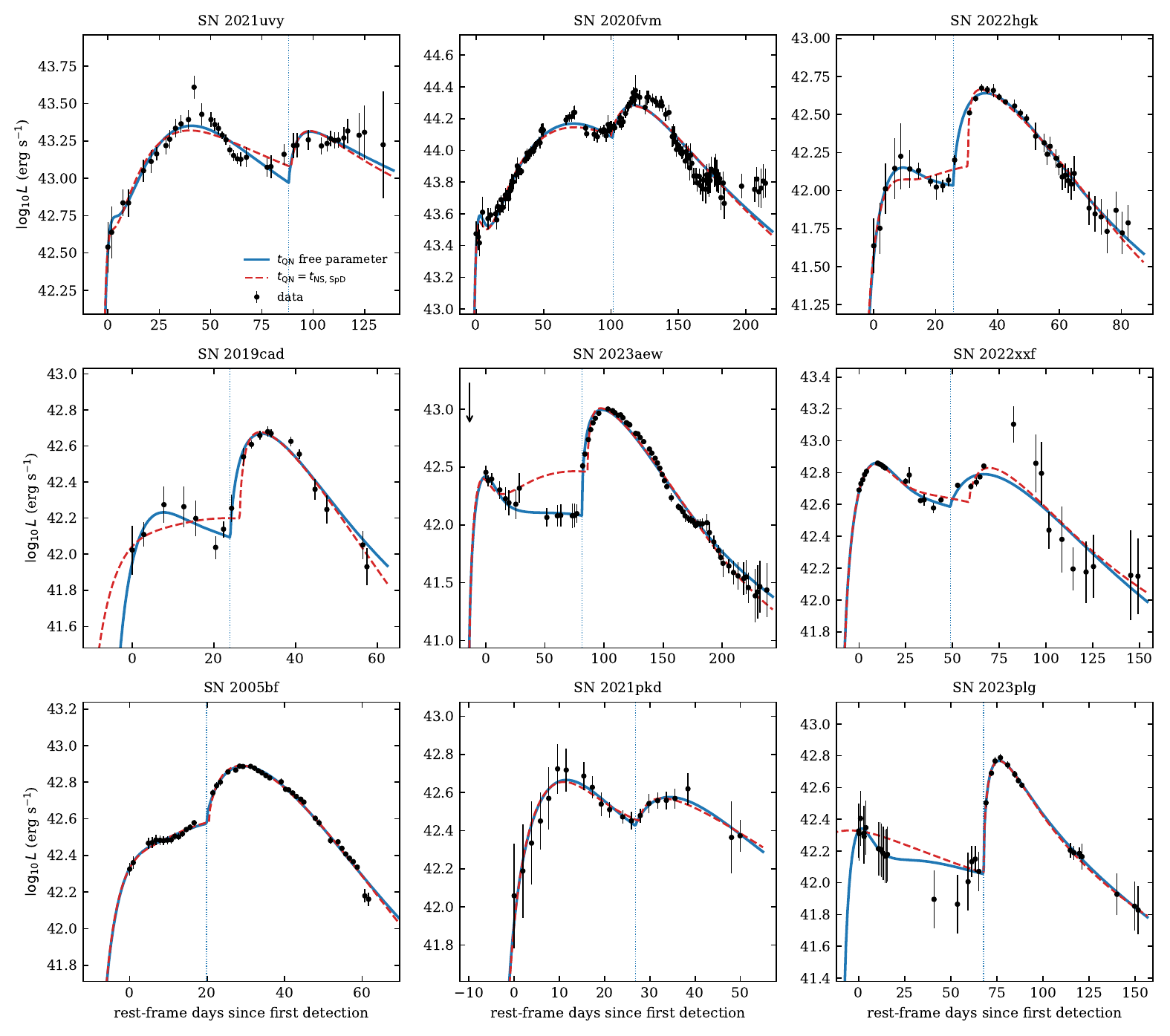}
\end{center}
\caption{Luminosity of the nine events (points) and the best fits of the model. The points are blackbody luminosities from the $r$ magnitude and the color temperature (Section~\ref{sec:data}); neighboring points share a temperature, so their errors are correlated. Solid: $\tqn$ is a free parameter; the dotted vertical line marks its fitted value. Dashed: the conversion is tied to the spin-down time of the NS, $\tqn=\tns$ (Equation~(\ref{eq:tie})). The arrow in the panel of SN~2023aew marks the time of the first maximum seen by TESS, before the ZTF coverage; its height has no meaning. \label{fig:lum}}
\end{figure*}

\section{Results} \label{sec:results}

\subsection{Fits with $\tqn$ as a free parameter} \label{sec:free}

\begin{table*}
\caption{Fits to the luminosity with $\tqn$ as a free parameter. \label{tab:results}}
\begin{center}
\begin{tabular}{lcccccc}
\hline
Event & $N$ & $\chi^2$ & $\tqn$ after first & $\tqn$ after & $\Lhs(\tqn)$ & $B_{\rm HS}/B_{\rm NS}$ \\
 & & & detection (d) & explosion (d) & ($10^{43}\ergs$) & \\
\hline
SN 2021uvy & 40 & 32 & 88--89 & 91--92 & 2.5--8.5 & 1.5--1.8 \\
SN 2020fvm & 133 & 140 & 101 & 104 & 39--42 & 1.7 \\
SN 2022hgk & 40 & 9 & 26--28 & 29--32 & 0.9--1.2 & $\ge3$ \\
SN 2019cad & 19 & 9 & 24--26 & 29--38 & 1.0--1.4 & $\ge3$ \\
SN 2023aew & 70 & 63 & 82 & 105--110 & 4.1--4.4 & 7--10 \\
SN 2022xxf & 31 & 25 & 42--52 & 52--62 & 0.5--1.2 & $\ge1.8$ \\
SN 2005bf & 46 & 9 & 18--20 & 27--41 & 1.8--2.2 & 2.0--2.4 \\
SN 2021pkd & 21 & 3 & 6--48 & 9--51 & 0.2--1.0 & $\ge1$ \\
SN 2023plg & 34 & 5 & 68 & 77--127 & 0.9--1.1 & 2.9--6.3 \\
\hline
\end{tabular}
\end{center}
\tablecomments{$N$ is the number of observed luminosity points. Ranges cover all solutions within $\Delta\chi^2=10\max(1,\chi^2_{\rm min}/N)$ of the best one, where $\chi^2_{\rm min}$ is the $\chi^2$ of the best fit. All times are in the rest frame of the SN, that is, observed intervals divided by $1+z$. $\Lhs(\tqn)$ is the spin-down power of the HS at the conversion, before leakage. Where only a lower limit is given for the field ratio, solutions in which nickel alone powers the first peak fit equally well. For SN~2023aew the fit does not fix the explosion epoch (the first maximum is outside the data; the fit itself gives 97 to 108~days); the interval quoted assumes an explosion 10 to 15~days before the first maximum seen by TESS. For SN~2023plg nothing limits the explosion epoch and the field ratio rests on the assumed first peak; the interval quoted is that of the acceptable fits, which place the explosion 9 to 59~days before the first detection. For SN~2021pkd the acceptable solutions include some with no change of the field (see text).}
\end{table*}

Figure~\ref{fig:lum} (solid curves) and Table~\ref{tab:results} give the outcome. A single increase of the field, at one time, reproduces both peaks and the minimum between them (in SN~2005bf, whose early maximum is a shoulder in the luminosity, the shoulder and the main peak). With ten free parameters, the reduced $\chi^2$ is 1.1 for SN~2021uvy and SN~2020fvm, 1.0 for SN~2019cad and SN~2023aew, 1.2 for SN~2022xxf, and 0.2 to 0.3 for SN~2022hgk, SN~2005bf, SN~2021pkd and SN~2023plg, whose luminosity errors are large compared with the scatter of the points; SN~2019cad and SN~2021pkd have only nine and eleven degrees of freedom.

SN~2022hgk and SN~2019cad resemble each other photometrically \citep{Sharma2025}, and the fits return the same picture for both: a faint first peak, to which nickel contributes most of the light at maximum, a conversion 29 to 38~days after the explosion, and a spin-down power of about $10^{43}\ergs$ thereafter. SN~2021uvy and SN~2020fvm, the two luminous events, have peaks of nearly equal height and require only a modest increase of the field, by factors of 1.5 to 1.8, about 91 and 104~days after the explosion.

In SN~2023aew the model reproduces what ZTF observed: the decline, the plateau of about fifty days, the abrupt rise and the long decline. The first maximum lies outside the fitted data; the best fit places the explosion at the earliest epoch we allow and its first maximum, made almost entirely by nickel, about two weeks later than the maximum seen by TESS (arrow in Figure~\ref{fig:lum}). On the plateau the light comes from nickel at first and increasingly from the NS, which supplies about half of it just before the conversion. This event was modeled in \citet{Ouyed2025} with a conversion 105 to 109~days after the explosion, a change of the ejecta mass and opacity at the conversion, and either circumstellar interaction or the spin-down of the NS for the plateau. The present fit changes only the field and uses no circumstellar material. It places the conversion 105 to 110 rest-frame days after an explosion 10 to 15~days before the first maximum, and gives a HS with a period near 22~ms and a field near $10^{15}$~G, against 28 to 31~ms and 2 to $8\times10^{14}$~G in the earlier work; both conversion times rest on an assumed explosion epoch. The undulations after the second maximum are addressed in \citet{Ouyed2025}.

In SN~2022xxf the model reproduces the first peak, the minimum, the onset of the rebrightening about 50~days after first detection, and the decline after day 100, in the luminosity and in both bands (Appendix~\ref{app:bands}). It does not reproduce the top of the second peak: the model reaches its second maximum near day 67 at $6\times10^{42}\ergs$, while the one ZTF epoch near the observed maximum, at day 83, is 0.4~dex ($3\sigma$) above the model, and the two epochs that follow, near days 95 and 98, are 0.2~dex above it. The published light curve rises for about forty days and then drops by more than a magnitude in less than two weeks \citep{Kuncarayakti2023}; after the conversion the spin-down power can only decline, so a rise that slow followed by a drop that fast is beyond a single conversion. The spectra show narrow lines from the second rise onward, which \citet{Kuncarayakti2023} attribute to circumstellar material free of hydrogen and helium, ejected within about a year before the explosion. We therefore read the event as a conversion, which accounts for the onset of the rebrightening and for the decline that follows, with interaction on top of it at the maximum. The interaction need not be large. The luminosity in excess of the model between days 60 and 112 amounts to $1.1\times10^{49}$~erg ($0.3$ to $2.2\times10^{49}$~erg with the errors), about a third of what the model radiates after the conversion. Ejecta moving at 14,000$\kms$ supply it by sweeping up 0.01 to $0.02\,\msun$ of circumstellar material (0.003 to $0.04\,\msun$ with the errors) at about $10^{16}$~cm, for a conversion of kinetic energy to light with an efficiency of 0.3 to 0.5. This is an order of magnitude less than the $0.24\,\msun$ required when interaction alone powers the second peak \citep{Takei2024}. The light curve itself does not determine how the second peak is shared between the conversion and the interaction, and the time of the conversion is less certain for this event than for the others (Table~\ref{tab:results}).

The model follows SN~2005bf more closely than any other event, to 0.02~dex. The conversion falls 18 to 20~days after the first detection, in the gap of five days that precedes the second rise, and the HS, with a period of 31 to 33~ms and $3.3$ to $3.6\times10^{49}$~erg of rotational energy, spins down in 19 to 21~days. In all acceptable fits the first peak is powered by the NS, with a field of about $7\times10^{14}$~G that the conversion doubles, and by at most $0.05\,\msun$ of nickel. \citet{Maeda2007} found that the luminosity at 270~days allows at most $0.08\,\msun$ of nickel, where nickel-powered models of the two peaks need $0.32\,\msun$ \citep{Tominaga2005}, and proposed a magnetar of $10^{14}$ to $10^{15}$~G with a period near 10~ms; the NS of our fits has a field in that range and rotates more slowly. In their picture the magnetar is present from the explosion and powers the main maximum; we have not fitted that alternative, and our fits end at day 62 and are not tested against the luminosity at 270~days.

SN~2023plg behaves as its analog SN~2023aew does: a plateau, an abrupt rise 68~days after the first detection, and a long decline. The HS has a period of 31 to 39~ms and a spin-down time of 28 to 44~days, against 22~ms and 18 to 20~days in SN~2023aew, and its core lies at or near the limit of 3~km. The first peak of this event is not constrained by the data (Section~\ref{sec:data}), and neither is the date of its explosion.

For SN~2021pkd the model reproduces both maxima, with $\chi^2=2.9$ for 21 points and the conversion 27~days after the first detection. A single engine with no change of the field gives $\chi^2=11.3$ and misses the minimum between the maxima, but with so few points it is not excluded by the criterion of Table~\ref{tab:results}; the acceptable conversion times accordingly run from 6 to 48~days. In the best fit nickel alone, $0.2\,\msun$, powers the first peak.

The quantity that the fits determine best is the time of the conversion, and Table~\ref{tab:results} gives it in two ways. Counted from the first detection, whose date is known, it varies by at most three days among all acceptable solutions, except in SN~2022xxf and SN~2021pkd. Counted from the explosion it is less certain, because the date of the explosion is itself fitted and precedes the first detection by a number of days that the data constrain less well. The spin-down power immediately after the conversion is determined to within a factor of about 1.3, except in SN~2021uvy, SN~2022xxf and SN~2021pkd.

In SN~2021uvy, SN~2023aew and SN~2023plg the second peak is hotter than the minimum that precedes it, while the blackbody radius does not grow (Appendix~\ref{app:TR}), as \citet{Kangas2024} found for SN~2023aew. Both heating from within and interaction with thin material produce this.

\subsection{Could nickel power the second peak?}

If the second peaks were instead powered by radioactivity, the nickel required would be 0.25 to $0.32\,\msun$ for SN~2022hgk and SN~2019cad, close to the value \citet{Gutierrez2021} obtained for SN~2019cad, about $1\,\msun$ for SN~2023aew, more than $3\,\msun$ for SN~2021uvy and of the order of the ejecta mass for SN~2020fvm (Appendix~\ref{app:ni}). For SN~2005bf, published nickel-powered models need $0.32\,\msun$ \citep{Tominaga2005}, four times what its luminosity at 270~days allows \citep{Maeda2007}. We have not made the estimate for SN~2021pkd and SN~2023plg. The conversion needs no nickel beyond that of the first peak, and it treats the faint and the luminous events alike.

\section{What sets the delay} \label{sec:delay}

The conversions take place one to four months after the explosion. What can set such a delay? The NS is born with its core above $\rho_{\rm dec}$ but still hadronic (Section~\ref{sec:qcd}), and the core converts once a drop of quark matter large enough to grow has nucleated in it. The time this takes, the nucleation time $t_{\rm nuc}$, falls exponentially as the central pressure rises \citep[][Appendix A]{Ouyed2026b}. There is therefore a central density $\rho_{\rm nuc}>\rho_{\rm dec}$ above which the wait is too short to be seen: a star whose nucleation time is shorter than about a day converts before its SN has risen, and the SN has one peak. We place $\rho_{\rm nuc}$ where $t_{\rm nuc}$ is one day, and the exact choice matters little because $t_{\rm nuc}$ is so steep. The conversion is then governed by a threshold in central density, as suggested in \citet{Ouyed2025}. A star born with $\rho_{\rm c}\ge\rho_{\rm nuc}$ converts within a day of its birth; we say that it converts at once. A star born with $\rho_{\rm dec}<\rho_{\rm c}<\rho_{\rm nuc}$ converts late, and it can do so in two ways. Its spin-down can raise the central density to $\rho_{\rm nuc}$; the delay is then set by the astrophysics of the star and is of the order of its spin-down time, as in Equation~(\ref{eq:tie}). Or the star can wait for quark matter to nucleate at the density it has; the delay is then set by the physics of the transition,
\begin{equation}
\tqn=t_{\rm nuc}(\rho_{\rm c}). \label{eq:tnuc}
\end{equation}
The star converts by whichever of the two comes first. We take the two clocks in turn and then ask which of them applies to the nine events.

\subsection{Spin-down: $\tqn\simeq\tns$} \label{sec:tie}

Rotation lowers the central density of a star, and the density rises as the star spins down \citep{Hartle1967,Cook1994}; \citet{Glendenning1997b} and \citet{Staff2006} studied the conversion of the core that this rise can trigger. Let $\rho_{\rm c,0}$ be the central density the star would have at rest, and $\epsilon$ the fraction by which rotation at period $P$ lowers it. For slow rotation $\epsilon$ scales with the square of the spin frequency \citep{Hartle1967}, and at the mass-shedding limit, where the star rotates as fast as it can without losing matter at its equator, it is 18\% to 22\% for three of the four equations of state of \citet{Staff2006}, so that
\begin{equation}
\epsilon(P)\simeq0.2\left(\frac{0.8~{\rm ms}}{P}\right)^{2}. \label{eq:eps}
\end{equation}
The coefficient is for the stars of 1.5 to $2.2\,\msun$ of \citet{Staff2006}, and we assume it for $2\,\msun$; it depends on the equation of state and on the mass, and is uncertain by a factor of a few. It gives 1.4\% at 3~ms, 0.13\% at 10~ms and 0.03\% or less from 20~ms; \citet{Staff2006} already noted that the central density hardly changes once the period exceeds about 3~ms.

A star born with period $P_{\rm NS}$ has $\rho_{\rm c}=\rho_{\rm c,0}(1-\epsilon_0)$, with $\epsilon_0=\epsilon(P_{\rm NS})$. As the star spins down, $P^2=P_{\rm NS}^2(1+t/\tns)$, and the fraction by which rotation lowers the central density shrinks as $\epsilon(t)=\epsilon_0/(1+t/\tns)$. The central density reaches $\rho_{\rm nuc}$ when $\epsilon$ has fallen to the value $\epsilon_{\rm nuc}$ defined by $\rho_{\rm c,0}(1-\epsilon_{\rm nuc})=\rho_{\rm nuc}$, which depends only on the mass of the star. The conversion therefore takes place at
\begin{equation}
\frac{\tqn}{\tns}=\frac{\epsilon_0}{\epsilon_{\rm nuc}}-1. \label{eq:window}
\end{equation}
Spin-down can trigger the conversion only in stars with $0<\epsilon_{\rm nuc}<\epsilon_0$. A star with $\epsilon_{\rm nuc}>\epsilon_0$ is above $\rho_{\rm nuc}$ at birth and converts at once; a star whose central density is below $\rho_{\rm nuc}$ even at rest ($\epsilon_{\rm nuc}<0$) is never carried there by spin-down. For stars spread evenly over $0<\epsilon_{\rm nuc}<\epsilon_0$ the ratio of Equation~(\ref{eq:window}) has a median of one, and eight stars in ten lie between 0.11 and 9. Equation~(\ref{eq:tie}) is thus the typical outcome of a conversion triggered by spin-down, to within an order of magnitude either way.

The delay of a star born below $\rho_{\rm nuc}$ is therefore, to a good approximation, the shorter of the two times,
\begin{equation}
\tqn\simeq\min\left[\tns\left(\frac{\epsilon_0}{\epsilon_{\rm nuc}}-1\right),\ t_{\rm nuc}(\rho_{\rm c})\right], \label{eq:min}
\end{equation}
where the first term exists only for $0<\epsilon_{\rm nuc}<\epsilon_0$.

\begin{table*}
\caption{Fits with the conversion tied to the spin-down time of the NS, $\tqn=\tns$. \label{tab:tie}}
\begin{center}
\begin{tabular}{lccccccc}
\hline
Event & $N$ & $\chi^2$ & $\chi^2$ & $P_{\rm NS}$ & $B_{\rm NS}$ & $B_{\rm HS}$ ($r_{\rm c}$) & $\tqn/\tns$ \\
 & & tied & free & (ms) & ($10^{14}$ G) & ($10^{14}$ G; km) & in the free fit \\
\hline
SN 2021uvy & 40 & 41 & 32 & 10 & 2.2--2.3 & 3.3--3.5 (1.8) & 0.94--0.99$^{a}$ \\
SN 2020fvm & 133 & 156 & 140 & 3.1 & 0.7 & 1.2 (1.3) & 0.32--0.35 \\
SN 2023aew & 70 & 146 & 63 & 19--21 & 3.6--4.6 & 15--27 (3.0--3.6) & 0.07--0.10 \\
SN 2022hgk & 40 & 17 & 9 & 41--43 & 15--16 & 79--125 (5.1--6.0$^{b}$) & $\le0.13$ \\
SN 2019cad & 19 & 13 & 9 & 42--45 & 15--16 & 48--82 (4.4--5.2) & $\le0.19$ \\
SN 2022xxf & 31 & 28 & 25 & 26--31 & 6.4--8.1 & 28--115 (3.7--5.8) & $\le0.28$ \\
SN 2005bf & 46 & 9 & 9 & 25--28 & 8.6--11 & 23--29 (3.4--3.7) & 0.43--0.63 \\
SN 2021pkd & 21 & 4 & 3 & 25--63 & 3.8--25 & 3.8--99 (0.5--5.6) & $\le0.49$ \\
SN 2023plg & 34 & 9 & 5 & 27--35 & 5.2--8.2 & 16--108 (3.0--5.7) & 0.10--0.79$^{c}$ \\
\hline
\end{tabular}
\end{center}
\tablecomments{``Tied'' fits impose Equation~(\ref{eq:tie}); ``free'' fits are those of Table~\ref{tab:results}, in which $\tqn$ and $B_{\rm NS}$ are free parameters and the core radius is limited to 3~km. Periods and fields are those of the tied fits, in the convention of Equation~(\ref{eq:tns}). The core radius $r_{\rm c}$, in parentheses, is not an independent quantity: it is the field $B_{\rm HS}$ restated through Equation~(\ref{eq:bhs}) for $B_{\rm c}=10^{17}$~G; ranges cover the acceptable solutions as in Table~\ref{tab:results}. The last column is the range of the ratio among the acceptable free fits. $^{a}$Free fits with $\chi^2=41.0$--41.4, within the range accepted in Table~\ref{tab:results}; the free fit with $\chi^2=32$ has 0.014. $^{b}$At the upper limit of 6~km. Upper limits: nickel can make the first peak (Table~\ref{tab:results}), so the ratio has no lower bound. These limits, and the periods of SN~2022hgk and SN~2019cad in the free fits, hold for cores of 3~km or less; with larger cores a ratio of one is acceptable for SN~2022hgk, SN~2019cad, SN~2022xxf, SN~2005bf, SN~2021pkd and SN~2023plg (columns 3 and 4). $^{c}$The explosion epoch of SN~2023plg is not constrained, so neither is this ratio.}
\end{table*}

To see how the nine events compare with Equation~(\ref{eq:tie}), we refitted them with that equation imposed, so that the field of the NS follows from Equation~(\ref{eq:btied}) and there are nine free parameters instead of ten. As before, $B_{\rm HS}\ge B_{\rm NS}$. The core radius was allowed up to 6~km, because for SN~2022hgk and SN~2019cad the fields that Equation~(\ref{eq:btied}) gives the NS, $1.6\times10^{15}$~G, already equal the field of a 3~km core. The dashed curves of Figure~\ref{fig:lum} and Table~\ref{tab:tie} give the result.

SN~2021uvy and SN~2020fvm are fitted with $\chi^2=41$ for 40 points and 156 for 133, against 32 and 140 when $\tqn$ is free; by the criterion of Table~\ref{tab:results} the first is acceptable and the second is not (the limit is 150). The NSs have periods of 10 and 3~ms and fields of 2.3 and $0.7\times10^{14}$~G; the HSs have fields of 3.5 and $1.2\times10^{14}$~G, from cores of 1.8 and 1.3~km. For SN~2021uvy the free fits had already found this solution, from eight of their 21 starting points, with $\chi^2$ of 41.0 to 41.4; their lower $\chi^2$ belongs to a different solution, with a period of 1.5~ms and a field of $4\times10^{12}$~G, in which the conversion comes after 0.014 of a spin-down time. For SN~2020fvm the free fit has the conversion at 0.35 of a spin-down time, and the tied solution is reached from only three of the 21 starting points.

SN~2022hgk and SN~2019cad are also fitted, with $\chi^2=17$ for 40 points and 13 for 19, and the dashed and solid curves are hard to tell apart after the conversion. The stars required are, however, extreme: NSs with fields of $1.6\times10^{15}$~G at periods of 41 to 45~ms, and HSs with fields near $10^{16}$~G, from cores of 4.4 to 6~km (2 to 2.8~km for $B_{\rm c}=10^{18}$~G), which release their remaining rotational energy, about $9\times10^{48}$~erg, in one to eight days. With $\tqn$ free and a core of 3~km or less, these two events convert before 0.13 (SN~2022hgk) and 0.19 (SN~2019cad) of a spin-down time and release the energy over weeks. SN~2022xxf behaves in the same way. It is fitted with $\chi^2=28$ for 31 points, against 25, but with a NS of 6 to $8\times10^{14}$~G at 26 to 31~ms and a HS of 0.3 to $1.2\times10^{16}$~G, from a core of 3.7 to 5.8~km; the conversion then comes 59 to 67~days after first detection, only two of the 21 starting points reach this solution, and its ejecta mass is at the upper limit of $40\,\msun$. With $\tqn$ free and a core of 3~km or less it converts before 0.28 of a spin-down time.

SN~2023aew is fitted much less well, with $\chi^2=146$ against 63. The NS then still injects $2.3\times10^{42}\ergs$ just before the conversion, and the model is 2.4 times too bright on the plateau that precedes the second rise (Figure~\ref{fig:lum}). In the free fits the conversion comes at 0.07 to 0.10 of a spin-down time.

The three other events of ordinary luminosity are fitted as well with the conversion tied as with $\tqn$ free: $\chi^2=9$ for the 46 points of SN~2005bf in both cases, 4 against 3 for the 21 points of SN~2021pkd, and 9 against 5 for the 34 points of SN~2023plg. SN~2005bf then has a NS of 0.9 to $1.1\times10^{15}$~G at 25 to 28~ms and a HS of 2.3 to $2.9\times10^{15}$~G, from a core of 3.4 to 3.7~km, just above the limit of the free fits; with $\tqn$ free its conversion already comes at 0.43 to 0.63 of a spin-down time, the closest to one among the slow rotators whose ratio is constrained. SN~2021pkd is fitted by stars from one end of the allowed ranges to the other, with cores of 0.5 to 5.6~km, and does not constrain the relation. SN~2023plg is fitted only with the explosion 19 to 60~days before the first detection, the best fit at the earliest epoch we allow and without nickel; since nothing was observed before the first detection, this event does not constrain the relation either.

In summary, a conversion after one spin-down time is acceptable for five of the seven events whose data constrain it: naturally for SN~2021uvy; with a core of 3.4 to 3.7~km for SN~2005bf; and only with extreme stars, of cores 3.7 to 6~km, for SN~2022hgk, SN~2019cad and SN~2022xxf. SN~2021pkd and SN~2023plg do not constrain it. It is not acceptable for SN~2020fvm, by a small margin, nor for SN~2023aew, by a large one. The two sets of fits are not nested, since the tied fits use cores that the free fits were not allowed; in both sets only the product of ejecta mass and opacity is determined; and the differences in $\chi^2$ rank the fits without being significances, because neighboring luminosity points share a color temperature. The nine events do not require Equation~(\ref{eq:tie}), and SN~2023aew excludes it.

Nor can Equation~(\ref{eq:tie}) apply to every massive NS. In \citet{Ouyed2026b} the SLSNe-I are the NSs with cores above $\rho_{\rm dec}$ that are born with periods below about 5.5~ms and spin-down times below about a year, and each converts after about one spin-down time. We drew that class from the birth distributions and the spin-down time adopted there: log-normal periods with a median of 200~ms and a width of 0.72~dex, and log-normal fossil fields with a median of $10^{12.5}$~G and a width of 0.61~dex, independent of each other. In 70\% of the class the spin-down time exceeds 50~days, and the median is 107~days; over the uncertainties quoted for the two widths the fraction runs from 53\% to 93\%. Before it converts, such a star is a fossil magnetar that supplies, with the rotational energy and spin-down time of that paper, more than $10^{44}\ergs$ at birth in nine cases out of ten, so the first maximum is already superluminous. At the conversion half of the rotational energy is left, and a large rise of the field releases it within days. For a star born at 3~ms with a spin-down time of 100~days, inside $5\,\msun$ of ejecta of opacity 0.1~cm$^2$~g$^{-1}$ moving at $10^4\kms$, which converts into a HS with a spin-down time of 3~days, the second maximum is 2.4 times as luminous as the first when $\gamma$-rays leak with an opacity of 0.01~cm$^2$~g$^{-1}$, and 9 times with full trapping; for a spin-down time of 300~days with the same leakage the two maxima are equal.

A conversion after one spin-down time in every massive NS, followed by a large rise of the field, therefore predicts that half or more of the SLSNe-I show a second maximum, comparable to the first or brighter, 50 to 365~days after the explosion, which the observed samples do not show. In the ZTF sample, \citet{Chen2023b} find strong undulations in 12 of the 40 best observed events, all after maximum, with a median energy of 1.7\% of the radiated energy; \citet{Hosseinzadeh2022} find bumps on the decline in 44\% to 76\% of 34 events. Events with two maxima of comparable energy, such as SN~2020fvm, are exceptions in these samples. The comparison rests on the population of \citet{Ouyed2026b}, on periods and fields being uncorrelated, and on one-zone estimates; only a strong tendency for fast rotators to be born with weak fields would alter it.

Equation~(\ref{eq:window}) avoids this, because spin-down delays the conversion only in the stars born within $\epsilon_0$ of $\rho_{\rm nuc}$, which are a fraction of order $\epsilon_0$ of the massive NSs if their central densities are spread over a range comparable to $\rho_{\rm nuc}$ itself. The others convert at once, or wait for nucleation. Any other late rise of the central pressure acts as spin-down does: fallback of $10^{-4}\,\msun$ over months would suffice \citep[e.g.,][]{Berezhiani2003}, and the light curves cannot tell it from spin-down.

\subsection{Nucleation: $\tqn=t_{\rm nuc}$} \label{sec:threshold}

A star whose central density is below $\rho_{\rm nuc}$ even at rest is not carried to $\rho_{\rm nuc}$ by its spin-down, and converts after the nucleation time at its own central density (Equation~(\ref{eq:tnuc})). The drop of quark matter forms by quantum tunneling through the barrier set by the surface tension between the two phases, which is why $t_{\rm nuc}$ is exponential in the central pressure \citep[][Appendix A]{Ouyed2026b}. In published calculations, for cold stars lighter than $2\,\msun$, it falls from about $10^{12}$~yr to a few years when the mass of the star is raised by less than one percent \citep[e.g.,][]{Berezhiani2003,Bombaci2004}. With that steepness, twelve orders of magnitude per percent in mass, nucleation times between ten days and a year occupy an interval of only about 0.1\% in mass, which is 0.2\% to 2\% in central density for the equations of state of Appendix~\ref{app:core}, the larger value applying to stars close to the maximum mass.

A delay of months requires a star born within a few percent of $\rho_{\rm nuc}$ (within $\epsilon_0$ for spin-down, within 0.2\% to 2\% for nucleation), so such delays are rare. And because $t_{\rm nuc}$ is exponential in a quantity over which the stars are spread smoothly, conversions come in equal numbers per decade of delay: of the conversions later than $t_{\rm min}$, the fraction with delays between $t_1$ and $t_2$ is
\begin{equation}
f(t_1,t_2)=\frac{\log(t_2/t_1)}{\log(t_{\rm H}/t_{\rm min})}, \label{eq:frac}
\end{equation}
with $t_{\rm H}$ the age of the Universe. For $t_{\rm min}=10$~days, 13\% fall within the first year, where they are the second peaks of SNe.

\begin{figure}
\begin{center}
\includegraphics[width=0.48\textwidth]{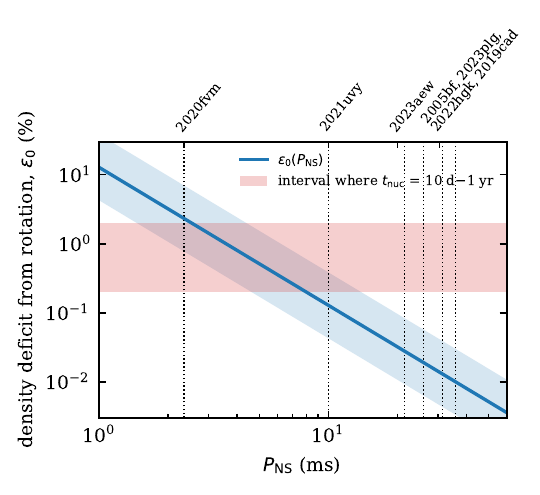}
\end{center}
\caption{The two clocks. Line: the fraction $\epsilon_0$ by which rotation lowers the central density of the NS at birth (Equation~(\ref{eq:eps})), against its period; the band around it is a factor of three either way. Horizontal band: the width of the interval of central density in which the nucleation time $t_{\rm nuc}$ is ten days to a year, for the equations of state of Appendix~\ref{app:core}. Where the line lies above the band, spin-down sets most delays of months; where it lies below, nucleation does. Dotted vertical lines: the periods of the NSs in the events of Table~\ref{tab:delay}, from the fits; the value of $\epsilon_0$ for each event can be read from the line. \label{fig:threshold}}
\end{figure}

Which of the two clocks sets a delay of months depends on the spin (Figure~\ref{fig:threshold}). The interval of central density opened by spin-down, $\epsilon_0$, is to be compared with the interval, 0.2\% to 2\%, in which $t_{\rm nuc}$ is itself ten days to a year. For periods of 1 to 2~ms spin-down opens the wider interval, and most stars that convert after months do so because spin-down carried them to $\rho_{\rm nuc}$. From about 10~ms the interval opened by spin-down is the narrower one, and a star that converts months after its birth has most likely done so by nucleation; its spin-down time is then irrelevant. The two intervals are equal at a period between about 3 and 10~ms, depending on the equation of state and on the uncertainty of Equation~(\ref{eq:eps}).

\subsection{The individual events} \label{sec:measure}

\begin{table}
\caption{The events and the two clocks. \label{tab:delay}}
\begin{center}
\footnotesize
\begin{tabular}{lcccl}
\hline
Event & $P_{\rm NS}$ & $\epsilon_0$ & $\tqn/\tns$ & Clock \\
 & (ms) & (\%) & & \\
\hline
SN 2020fvm & 2.3--2.4 & 2.3 & 0.32--0.35 & spin-down \\
SN 2021uvy & 10 & 0.13 & 0.94--0.99 & either \\
SN 2023aew & 21--22 & 0.028 & 0.07--0.10 & nucleation \\
SN 2022hgk & 35--37 & 0.010 & $\le0.13$ & nucleation \\
SN 2019cad & 32--38 & 0.010 & $\le0.19$ & nucleation \\
SN 2005bf & 25--27 & 0.019 & 0.43--0.63 & nucleation \\
SN 2023plg & 27--36 & 0.013 & 0.10--0.79 & nucleation \\
\hline
\end{tabular}
\end{center}
\tablecomments{Periods are those of the acceptable free fits, and the ratios are from the last column of Table~\ref{tab:tie}; for SN~2021uvy they are those of the solution with $\chi^2=41$. $\epsilon_0$ follows from Equation~(\ref{eq:eps}) and carries its factor-of-a-few uncertainty. The last column compares $\epsilon_0$ with the interval of 0.2\% to 2\% of Figure~\ref{fig:threshold}; for a star close to the maximum mass SN~2020fvm would be ``either'' and SN~2021uvy ``nucleation''. For the last five events the delay, 105--110~days for SN~2023aew, 29--38~days for SN~2022hgk and SN~2019cad, 27--41~days for SN~2005bf and 77--127~days for SN~2023plg (whose explosion epoch is not constrained), is then the nucleation time. SN~2022xxf ($\tqn/\tns\le0.28$) and SN~2021pkd ($\le0.49$) are omitted because their acceptable fits span periods of 3 to 34~ms and 3 to 58~ms.}
\end{table}

Table~\ref{tab:delay} shows where the fitted periods place each event, through Equation~(\ref{eq:eps}); the light curves do not measure the central density. SN~2020fvm and SN~2021uvy, with periods of 2.4 and 10~ms, rotate fast enough that spin-down could have set their delays; Equation~(\ref{eq:window}) then gives $\epsilon_{\rm nuc}\simeq1.7\%$ and 0.07\%, so that their central densities at birth were below $\rho_{\rm nuc}$ by $\epsilon_0-\epsilon_{\rm nuc}$, about 0.6\% and 0.06\%. SN~2023aew, SN~2022hgk, SN~2019cad, SN~2005bf and SN~2023plg, with periods of 21 to 38~ms, rotate too slowly for spin-down to matter, and their delays of one to four months are then nucleation times. The delay of SN~2005bf, about half of the spin-down time of its NS, is then a coincidence; one event cannot test this. The periods are fitted and not measured (Section~\ref{sec:limits}), and those of SN~2022hgk and SN~2019cad depend on the limit of 3~km on the core; what is secure is that the luminous events need rotational energies far larger than the faint ones.

A threshold also sets how rare such events are. A SLSN-I with two comparable peaks requires a NS that rotates fast, that has a fossil field strong enough for its spin-down to power the first peak, and that is born within $\epsilon_0$ of $\rho_{\rm nuc}$. The first two conditions define the SLSNe-I of \citet{Ouyed2026b}: in the birth distributions adopted there, 17\% of the NSs born with periods below 5.5~ms have a fossil field strong enough to spin down within a year. The third selects a fraction of order $\epsilon_0$ of them, if the central densities of massive NSs are spread over a range comparable to $\rho_{\rm nuc}$, and the median $\epsilon_0$ of that class is 1.6\%. One or two percent of the SLSNe-I should then show a second peak powered by a late conversion. This is an order-of-magnitude estimate; among the 78 SLSNe-I of the ZTF sample \citep{Chen2023a}, events with two maxima of comparable energy, such as SN~2020fvm, are exceptions, as it requires. A threshold thus accounts for the rarity of these events, where Equation~(\ref{eq:tie}) applied to every massive NS does not.

Three predictions follow. Among double-peaked events whose first peak demands a fast rotator, the ratio of the delay to the spin-down time should scatter about one over two orders of magnitude, with as many above as below. Among events with slow rotators the delay should bear no relation to the spin-down time. Because slow rotators are far more numerous at birth, a small fraction of ordinary stripped SNe should show a late second peak of modest energy.

\section{Discussion} \label{sec:discussion}

\subsection{Degeneracy between magnetic field and spin period} \label{sec:limits}

The light curves fix the time of the conversion and the power that follows. They do not fix the field and the spin of the HS separately. The power after the conversion is $\Lhs(\tqn)\propto B_{\rm HS}^{2}P_{\rm HS}^{-4}$, so a faster star with a weaker field and a slower star with a stronger field give the same second peak. The two can be separated only when the HS spins down within the time covered by the data: the decline of the second peak then follows the spin-down law and gives $\ths$. When $\ths$ is longer than the data, the decline is set by the leakage of the spin-down power and says nothing about the field. This is the case of SN~2021uvy, where the spin-down time of the best fit is years and fields from $7\times10^{12}$ to $3.5\times10^{14}$~G fit almost equally well; in its best fit the HS has only $7\times10^{12}$~G, from a core at the lower limit of 0.5~km, which still exceeds the $4\times10^{12}$~G of its NS (for so weak a fossil field Equation~(\ref{eq:rcmin}) requires only $r_{\rm c}>0.4$~km), and in the best fit of SN~2020fvm $5\times10^{13}$~G. The HSs of the luminous events need not be magnetars in the usual sense of the surface field. In the free fits of SN~2022hgk, SN~2019cad, SN~2005bf, SN~2021pkd and SN~2023plg the core radius runs to the upper limit of 3~km, so the fields near $1.5\times10^{15}$~G of those fits are set by that limit. That faint, narrow second peaks call for slow rotation and strong fields, and bright, broad ones for fast rotation and weaker fields, follows directly from Equation~(\ref{eq:sd}). The core radius is the field restated through Equation~(\ref{eq:bhs}), with $B_{\rm c}$ assumed.

The first peak requires an engine only in the luminous events. In SN~2022hgk and SN~2019cad nickel supplies most of the first maximum, and solutions in which nickel alone makes the first peak are as good; the ratio $B_{\rm HS}/B_{\rm NS}$ is then only a lower limit (Table~\ref{tab:results}). The same holds for SN~2021pkd. In SN~2005bf the fits have the NS power the first peak, but nickel is not excluded: \citet{Maeda2007} account for the early maximum with nickel in a low-mass outer component, within their limit of $0.08\,\msun$. The $0.45\,\msun$ of Appendix~\ref{app:same} is a one-zone figure and not a measurement. In SN~2023aew the first maximum lies outside the data, and in SN~2023plg it rests on an assumed temperature. For SN~2021uvy and SN~2020fvm, by contrast, the first peaks would require about $4\,\msun$ and more than $20\,\msun$ of nickel, so there the first peak needs an engine. These two NSs differ from the others in their fast rotation, 1.5 to 2.4~ms in the best fits (10~ms in the other solution of SN~2021uvy) against 21 to 46~ms, and not in a stronger fossil field.

\subsection{Limitations of the model and observational tests} \label{sec:limitations}

The model has several of its parameters settled at the limits we impose. The leakage opacity is at the lower limit of $0.01$~cm$^{2}$~g$^{-1}$ in most fits, at the edge of the range usually considered \citep{Wang2015}, and the opacity is at $0.2$~cm$^{2}$~g$^{-1}$ in seven of the nine fits. For SN~2021pkd and SN~2023plg the ejecta speed is adopted and not measured (Table~\ref{tab:sample}), and the masses and opacities of those fits carry that assumption. The ejecta speed is held fixed even where the rotational energy released exceeds the kinetic energy of the ejecta, as in SN~2021uvy; the acceleration of the ejecta by the engine is not included. The one-zone solution lets heat deposited at the center begin to emerge at once, so the model rises in about ten days after the conversion in SN~2022hgk, where diffusion from the center of ejecta of that age takes weeks; a layered calculation would give a slower rise or an earlier conversion, so the precision of a few days quoted for $\tqn$ is internal to the model. The ranges in Table~\ref{tab:results} are taken over the end points of a local search and are not confidence intervals. The times of the conversions and the powers that follow are the results we consider robust; the individual masses, opacities, fields and periods are not to be read as measurements.

We have not modeled the other explanations reviewed in Section~\ref{sec:intro}, but observations can separate them from a conversion. A decline that follows $t^{-2}$ long after the second maximum, spectra taken once the ejecta are transparent, and X-ray emission at the second peak distinguish a central engine from nickel and from circumstellar interaction. They do not distinguish a conversion from a magnetar whose field is amplified by some other means, as in \citet{Chugai2022}: the light curves are the same, and the conversion differs in supplying a cause. What distinguishes a conversion from a magnetar that has been present since the explosion is the origin of time: the power of the HS declines as $[1+(t-\tqn)/\ths]^{-2}$, counted from the conversion and not from the explosion, a difference that fades once the time since the conversion exceeds a few $\tqn$. SN~2023aew and SN~2021uvy are the events on which to look.

The model makes one prediction that contains no free parameter. It follows from the conservation of rotational energy across the conversion: the star keeps its spin when it converts, so the HS starts with the rotational energy $\Ehs$ that the NS has left (Equation~(\ref{eq:phs})). For dipole spin-down the power is the rotational energy left divided by the spin-down time at that moment. By the time of the conversion the NS has slowed, its spin-down time has grown from $\tns$ to $\tns+\tqn$, and its power is $\Lns(\tqn)=\Ehs/(\tns+\tqn)$. The HS has the same energy and the shorter spin-down time $\ths$ of its stronger field, so its power is $\Lhs(\tqn)=\Ehs/\ths$. The energy cancels in the ratio of the two, which leaves
\begin{eqnarray}
\ths&=&\frac{\tns+\tqn}{J},\nonumber\\
J&\equiv&\frac{\Lhs(\tqn)}{\Lns(\tqn)}=\left(\frac{B_{\rm HS}}{B_{\rm NS}}\right)^{2}, \label{eq:closure}
\end{eqnarray}
where $J$ is the factor by which the power of the engine rises at the conversion. Written with $J$, the relation contains no field, period or moment of inertia. It relates four quantities that are each read from the light curve through the diffusion model: the rate at which the engine of the first peak fades ($\tns$), the delay ($\tqn$), the size of the step ($J$), and the rate at which the engine of the second peak fades ($\ths$). The larger the step, the faster the decline that follows. A second peak powered by an unrelated source (nickel, circumstellar material or fallback) obeys no such relation, and neither does a change in the fraction of the spin-down power that is thermalized. The test requires an event whose first peak shows the spin-down of the NS, and photometry that follows the second peak long enough to measure its decline free of leakage. SN~2021uvy is of the right kind in one of its two solutions, but its data end too early. Appendix~\ref{app:same} applies a weaker form of the test, in which only the rotational energy is compared, to five of the present events: four cannot decide it, and in SN~2020fvm the two halves fitted separately do not agree.

\subsection{The ejecta of the conversion and LFBOTs} \label{sec:ejecta}

The fits neglect the outermost layers of the NS that the conversion is expected to eject. Their mass and speed are best treated as parameters, with $10^{-5}$ to $10^{-3}\,\msun$ favored on energy grounds \citep{Keranen2005}. If the conversion occurs in isolation, or after the SN ejecta have dispersed, the spin-down of the HS inside these light ejecta gives a transient that rises in about a week to a peak luminosity above $10^{43.5}\ergs$, which has been proposed as the origin of the luminous fast blue optical transients \citep[LFBOTs;][]{Ouyed2026a}. Inside a young SN the same ejecta, moving at a tenth of the speed of light, reach the inner SN ejecta within days, carry at most $10^{49}$~erg, and thermalize while the SN ejecta are still opaque, so the LFBOT is reprocessed into the second peak. We tested its effect on SN~2022hgk, the faintest event and therefore the most sensitive: the fit to the $g$ and $r$ bands deteriorates once the heat deposited by the collision exceeds about $10^{48}$~erg, which corresponds to roughly $10^{-4}\,\msun$ at $0.1c$. The light curves thus allow light ejecta and do not require them; the $\sim10^{-2}\,\msun$ adopted for LFBOTs in \citet{Ouyed2026a} is a hundred times more than this test allows for SN~2022hgk.

\subsection{Fast radio bursts} \label{sec:frb}

In \citet{Ouyed2026e} the sources of FRBs are QCD magnetars formed by the conversion of old NSs, with the delay taken to be the spin-down time of the pulsar, as a first approximation. Radio pulsars are born with periods of tens to hundreds of milliseconds, for which Equation~(\ref{eq:eps}) gives $\epsilon\sim10^{-4}$ to $10^{-6}$. A pulsar born within that margin of $\rho_{\rm nuc}$ still converts after about one spin-down time, but for most the delay is the nucleation time, and by Equation~(\ref{eq:frac}) about a third of the conversions then fall between a thousand and ten million years and about 10\% after a billion years. FRBs would follow star formation in the main, with a minority in old stellar populations. This is compatible with the host galaxies, which track a combination of stellar mass and star formation \citep{Horowicz2026,Loudas2025} and include a globular cluster \citep{Kirsten2022} and a quiescent elliptical \citep{Eftekhari2025}, but it is not evidence, since extended delays arise in other ways and we have not computed the host distribution that this clock predicts. The rates of \citet{Ouyed2026b,Ouyed2026e} were obtained with the spin-down clock; adding the nucleation clock changes the distribution of delays and is left for a later study. The double-peaked SNe and the FRB sources would then be the early and the late parts of one distribution of delays.

\subsection{The nucleation of quark matter} \label{sec:qcd8}

If the delays of the slow rotators are nucleation times, they bear on the transition to quark matter. A nucleation time of months requires a first-order transition with a finite surface tension between the two phases, since without a barrier the core converts as soon as quark matter is favored \citep[Section~4 of][]{Ouyed2025}; delays set by spin-down, as possibly in SN~2020fvm and SN~2021uvy, need no barrier. The density $\rho_{\rm dec}$ depends on the pressure of the quark phase, and the slightly higher $\rho_{\rm nuc}$ also on the surface tension, so the two together would fix the pressure of the quark phase and the surface tension for a given hadronic equation of state. The number of SNe with a late second peak and the distribution of their delays test how $t_{\rm nuc}$ depends on pressure. \citet{Ouyed2025} already read the delay of SN~2023aew as a nucleation time bearing on the surface tension, and \citet{Ouyed2026d} noted that double-peaked SLSNe-I could constrain $\rho_{\rm dec}$ and the surface tension. A quantitative constraint awaits nucleation times computed for hot stars of $2\,\msun$, and a population model in which the threshold replaces the spin-down clock.

The field of the HS adds a further constraint. The surface field of the HS is set by the size of its quark core, and the core extends to where the pressure has fallen to the pressure $P_{\rm dec}$ at which the two phases coexist. Its radius therefore depends on how far the central pressure $P_{\rm c}$ lies above $P_{\rm dec}$: $r_{\rm c}\simeq r_0[(P_{\rm c}-P_{\rm dec})/P_{\rm c}]^{1/2}$, where $r_0$ is 6.4 to 8.6~km for the four equations of state of Appendix~\ref{app:core}, and the field grows with the mass of the NS as $B_{\rm HS}\propto(M_{\rm NS}-M_{\rm dec})^{3/2}$, where $M_{\rm dec}$ is the mass of the NS whose central density equals $\rho_{\rm dec}$. For $B_{\rm c}=10^{17}$~G, the cores of the luminous events, 1.8~km or less in all the fits (1.3 to 1.8~km when the conversion is tied to the spin-down time; Table~\ref{tab:tie}), correspond to central pressures at most 8\% above $P_{\rm dec}$. Fields measured in a larger sample of double-peaked SNe would thus constrain the overpressure at which quark matter nucleates and the field $B_{\rm c}$ of its ferromagnetic phase. The present fits do not determine the fields well enough for this (Section~\ref{sec:limits}); in particular, they do not show the single core radius that the simplest form of the threshold would give (Appendix~\ref{app:core}).

\section{Conclusion} \label{sec:conclusion}

We have shown that one change, the conversion of the NS to a QCD magnetar at a time $\tqn$ after the SN, with the surface field rising from the fossil field of the NS to the field set by the quark core, reproduces the light curves of nine double-peaked stripped-envelope SNe, from the ordinary SN~2005bf, SN~2022hgk and SN~2019cad to the superluminous SN~2020fvm, with the same model and the same assumptions. SN~2022xxf needs in addition, at its second maximum, the circumstellar interaction that its spectra show; the 0.01 to $0.02\,\msun$ it requires is an order of magnitude less than when interaction alone powers the second peak. For SN~2021pkd the data are too sparse to exclude a single engine, and for SN~2023plg they do not constrain the first peak. The conversions take place about one to four months after the explosion. The light curves fix that time and the power that follows; they do not fix the field, the spin or the size of the quark core separately.

A conversion after one spin-down time of the NS, the relation of \citet{Ouyed2026b,Ouyed2026e}, is acceptable for five of the seven events whose data constrain it, four of them only with cores above 3~km; SN~2021pkd and SN~2023plg do not constrain it. SN~2020fvm disfavors it narrowly and SN~2023aew excludes it, in agreement with \citet{Ouyed2025}, where its delay was read as a nucleation time; and it cannot hold for every massive NS, since half or more of the SLSNe-I would then show a second maximum comparable to the first or brighter. We propose instead that the conversion is governed by a threshold in central density, $\rho_{\rm nuc}$. Stars born above it convert at once. Stars born just below it convert late: fast rotators after about one spin-down time, $\tqn\simeq\tns$, and slow rotators after the nucleation time of their metastable core, $\tqn=t_{\rm nuc}$. In this picture the size of the quark core, and with it the field of the QCD magnetar, grows with the mass of the NS above the deconfinement mass $M_{\rm dec}$, so that fields measured in a larger sample would constrain the overpressure at which quark matter nucleates; the present fits do not yet determine them well enough.

If this is correct, double-peaked SNe time the conversion of a NS, and their delays bear on how quark matter nucleates. The same nucleation times, extended to billions of years, would make the double-peaked SNe and the sources of FRBs \citep{Ouyed2026e} the early and late parts of one distribution of delays, and a delay of months that is a nucleation time requires a first-order transition with a finite surface tension. The late decline, late-time spectra and X-rays of well-chosen double-peaked SNe, beginning with SN~2023aew and SN~2021uvy, can test whether a magnetar born late, a QCD magnetar, is what powers their second peaks.

\begin{acknowledgments}
This research makes use of public data from the Zwicky Transient Facility, obtained through the ALeRCE broker, and of photometry of the Carnegie Supernova Project, obtained through the Open Supernova Catalog.
\end{acknowledgments}

\appendix

\section{Light curve and fitting procedure} \label{app:fit}

\emph{Light curve.} The luminosity follows from the one-zone diffusion solution for homologously expanding ejecta with central heating \citep{Arnett1982,Chatzopoulos2012},
\begin{equation}
L(t)=\frac{2}{t_{\rm d}}\,e^{-t^{2}/t_{\rm d}^{2}}\int_{0}^{t}e^{t'^{2}/t_{\rm d}^{2}}\,\frac{t'}{t_{\rm d}}\,L_{\rm in}(t')\,dt', \label{eq:arnett}
\end{equation}
where $t_{\rm d}=[2\kappa_{\rm ej} M_{\rm ej}/(13.8\,c\,v_{\rm ej})]^{1/2}$ is the diffusion time, $M_{\rm ej}$ the mass of the SN ejecta, $v_{\rm ej}$ their speed and $\kappa_{\rm ej}$ their opacity ($c$ is the speed of light); the code uses the form of \citet{Chatzopoulos2012} that includes the initial radius. The heating $L_{\rm in}$ is the sum of the spin-down power, $\Lns$ before $\tqn$ and $\Lhs$ after it (Section~\ref{sec:two}), and the decay of $^{56}$Ni and $^{56}$Co. The fraction of the spin-down power that is thermalized is $1-\exp(-A/t^{2})$ with $A=3\kappa_{\gamma}M_{\rm ej}/(4\pi v_{\rm ej}^{2})$ \citep{Wang2015}, where $t$ is the age of the ejecta and $\kappa_{\gamma}$ a single leakage opacity for both phases. The nickel may lie outside the center: its diffusion time is $f_{\rm Ni}t_{\rm d}$, and its $\gamma$-rays leak with a fixed opacity of $0.03$~cm$^{2}$~g$^{-1}$. In Equation~(\ref{eq:arnett}) heat deposited at the center begins to emerge immediately, whatever the age of the ejecta; this matters for the rise that follows the conversion (Section~\ref{sec:limitations}). The free parameters and their ranges are listed in Table~\ref{tab:par}; the ejecta speed is not free but held at the value of Table~\ref{tab:sample}. 

\begin{table}
\caption{Parameters of the model and their allowed ranges. \label{tab:par}}
\begin{center}
\begin{tabular}{ll}
\hline
Parameter & Range \\
\hline
Ejecta mass $M_{\rm ej}$ & 0.5--40 $\msun$ \\
Opacity $\kappa_{\rm ej}$ & 0.05--0.2 cm$^2$ g$^{-1}$ \\
NS period $P_{\rm NS}$ & 1--100 ms \\
NS field $B_{\rm NS}$ & $10^{11.5}$--$10^{15.5}$ G$^{a}$ \\
Nickel mass $M_{\rm Ni}$ & up to an event-specific limit \\
Nickel diffusion factor $f_{\rm Ni}$ & 0.05--1 \\
Leakage opacity $\kappa_\gamma$ & $\ge0.01$ cm$^2$ g$^{-1}$ \\
Explosion epoch & see note$^{b}$ \\
Conversion time $\tqn$ & 5--200 d after explosion \\
Core radius $r_{\rm c}$ & 0.5--3 km$^{c}$ \\
Ejecta speed $v_{\rm ej}$ & fixed (Table~\ref{tab:sample}) \\
\hline
\end{tabular}
\end{center}
\tablecomments{$^{a}$Not free in the tied fits, where it follows from Equation~(\ref{eq:btied}). $^{b}$Within its published uncertainty for SN~2021uvy, SN~2022hgk, SN~2019cad, SN~2022xxf and SN~2005bf; within five days of the first detection for SN~2021pkd, which ZTF did not detect two and four days earlier; free for SN~2020fvm, SN~2023aew and SN~2023plg (1 to 60~days before the first detection for the last). $^{c}$Up to 6~km in the tied fits; $B_{\rm HS}\ge B_{\rm NS}$ in all fits.}
\end{table}

\emph{Luminosity.} The photometry in each band is averaged by epoch. Epochs with both $g$ and $r$ (for SN~2020fvm and SN~2005bf, $g$ and $i$) within 1.5~days give a color, and colors are averaged in bins of six rest-frame days. Each color is converted to a blackbody temperature by passing redshifted blackbodies through the filter curves with the extinction of Table~\ref{tab:sample}; the temperature is interpolated in time and held constant outside the interval covered by colors. The $r$ magnitude of each epoch and that temperature give a radius and a luminosity. The error is the quadratic sum of the photometric error and the change in luminosity over the temperature range allowed by the color error, doubled outside the interval covered by colors. The quantity minimized is
\begin{equation}
\chi^{2}=\sum_{i}\frac{\left(\log L_{{\rm model},i}-\log L_{i}\right)^{2}}{\sigma_{i}^{2}+(0.04~{\rm dex})^{2}}, \label{eq:chi2}
\end{equation}
where the sum runs over the luminosity points $L_{i}$, $\sigma_{i}$ is the error of $\log L_{i}$ described above, and 0.04~dex is a floor added in quadrature. For SN~2022xxf only data to day 160 are used; later, the de-reddened colors are no longer those of a thermal continuum.

\emph{Search.} For each event, $\chi^2$ is minimized with the Nelder--Mead method, restarted three times, from 21 starting points that span core radii of 1 to 3~km, field ratios $B_{\rm HS}/B_{\rm NS}$ of 1.5 to 4, which by Equation~(\ref{eq:jump}) are jumps in power of 2 to 16, and a range of ejecta masses; these are starting values only, and the fit leaves them where the data require, as in SN~2023aew. The best solution found is reported, and its $\chi^2$ is $\chi^2_{\rm min}$. The search is local, and the number of starting points that end within the accepted range varies from all of them (SN~2019cad) to about half (SN~2021uvy, SN~2023aew) and a quarter (SN~2020fvm). Ranges in Table~\ref{tab:results} are taken over all solutions within $\Delta\chi^{2}=10\max(1,\chi^{2}_{\rm min}/N)$ of the best. The tied fits of Section~\ref{sec:tie} use 21 starting points built for that condition, with the period set by the energy of the second peak and field ratios of 2 to 5.

\section{Fits to the individual bands} \label{app:bands}

\begin{figure*}[t!]
\begin{center}
\includegraphics[width=0.98\textwidth]{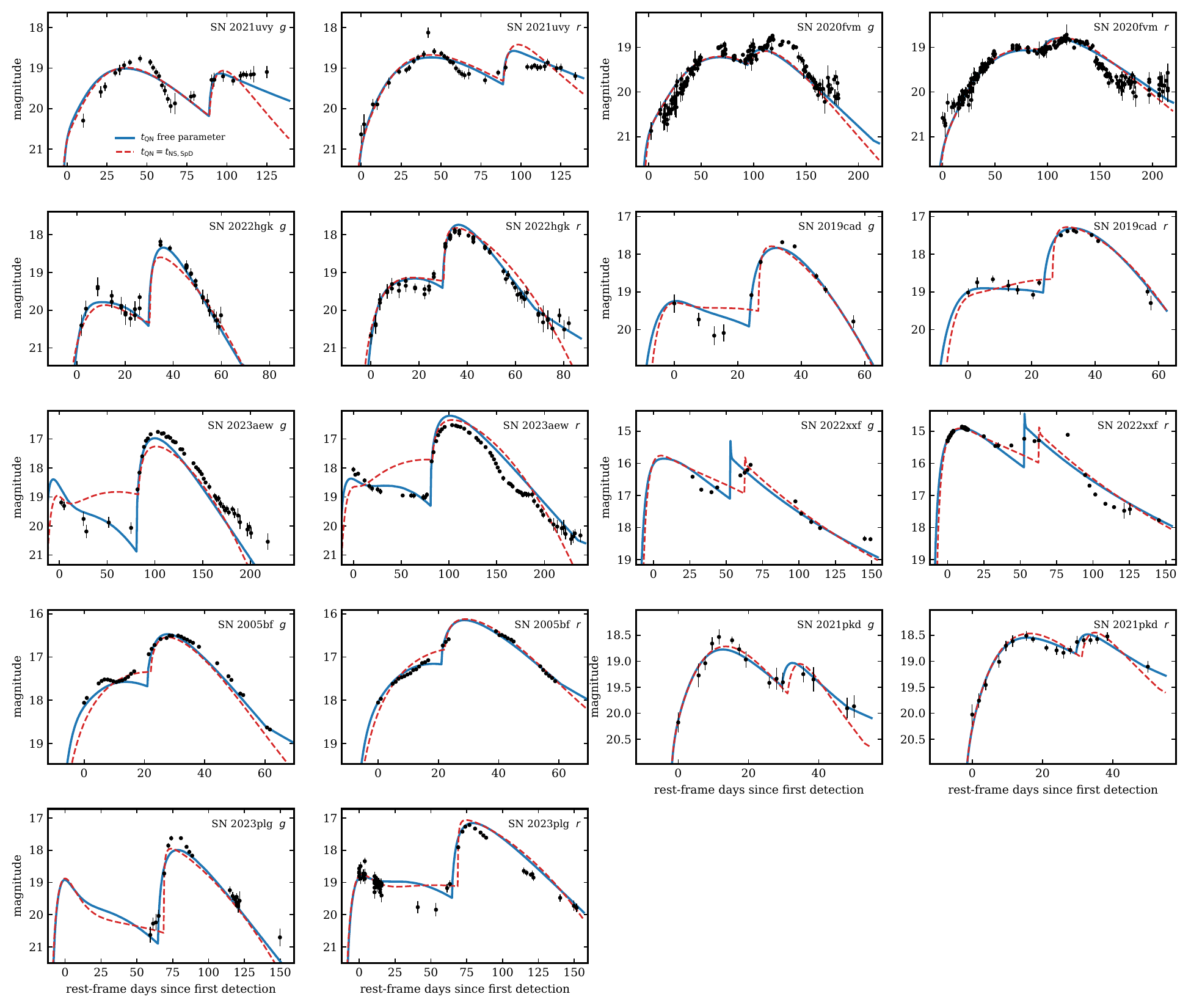}
\end{center}
\caption{Fits to the $g$ and $r$ magnitudes with the blackbody treatment of Appendix~\ref{app:bands}; each event occupies two adjacent panels, $g$ on the left and $r$ on the right. Solid: $\tqn$ as a free parameter; dashed: conversion tied to the spin-down time of the NS, $\tqn=\tns$. The spikes at the conversion in some panels are produced by the temperature rule of this treatment and are not a prediction of the model. \label{fig:bands}}
\end{figure*}

The model can also be compared with the $g$ and $r$ magnitudes directly, by assigning the luminosity to a blackbody at the photosphere of the expanding ejecta, with the temperature held once the photosphere begins to recede. Fits of this kind, with a floor of 0.1~mag on the errors, are shown in Figure~\ref{fig:bands} for $\tqn$ as a free parameter and for the conversion tied to the spin-down time of the NS ($\tqn=\tns$). With $\tqn$ free the root-mean-square residuals are 0.15 to 0.3~mag in $g$ and $r$ for SN~2021uvy, SN~2020fvm, SN~2022hgk, SN~2019cad, SN~2022xxf and SN~2023plg, 0.35 to 0.5~mag for SN~2023aew, and 0.07 to 0.16~mag for SN~2005bf and SN~2021pkd. The conversion times agree with those of Table~\ref{tab:results} to within about four days, and to within seven for SN~2020fvm, as they should since the photometry is the same. The tied fits are poorer in every event, as they are for the luminosity: $\chi^2=206$, 1262, 223, 61, 2070, 288, 361, 29 and 237 for SN~2021uvy, SN~2020fvm, SN~2022hgk, SN~2019cad, SN~2023aew, SN~2022xxf, SN~2005bf, SN~2021pkd and SN~2023plg, against 128, 1124, 99, 33, 968, 210, 143, 18 and 216 with $\tqn$ free, with residuals of 0.1 to 0.4~mag, and 0.65 to 0.7~mag for SN~2023aew. The residuals are largest for the events with broad second peaks, and the best parameters differ from those of the luminosity fits. The cause is the color: once the ejecta thin out, a blackbody at a receding photosphere gives temperatures well below those observed, so the model with the correct luminosity is too faint in the optical. This is a limitation of the emission model and not of the engine, and it is the reason the luminosity, with the temperature taken from the data, is the quantity fitted in this paper.

\section{Temperature and radius through the second peak} \label{app:TR}

\begin{figure*}[t!]
\begin{center}
\includegraphics[width=0.98\textwidth]{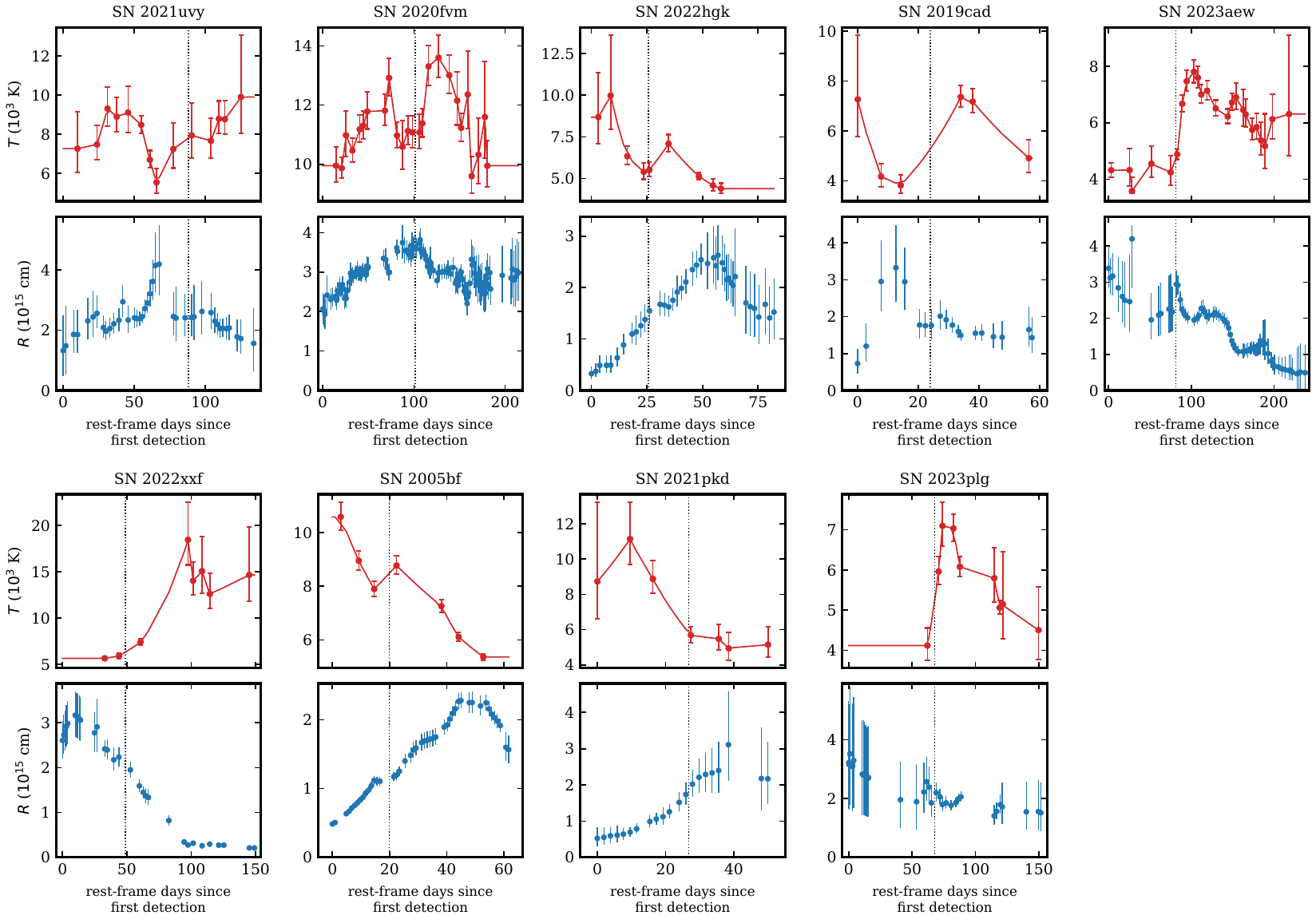}
\end{center}
\caption{Temperature and radius of the blackbody that reproduces the observed color and $r$ magnitude of each event. Both are derived from the photometry alone; no model curve is shown. {\bf Upper panel of each event}: the points with error bars are the temperatures of the colors averaged in six-day bins, for the adopted extinction, and the line is the interpolation between them, held at the nearest bin outside the epochs with colors. {\bf Lower panel}: the radius at each epoch with an $r$ measurement, from the $r$ magnitude and the interpolated temperature; the points are dense enough that no line is drawn, and the error of each combines the photometric error with the range of temperature allowed by the color. The dotted vertical line is the time of the conversion fitted by the model (Table~\ref{tab:results}). \label{fig:TR}}
\end{figure*}

Figure~\ref{fig:TR} shows the temperature and the radius of the blackbody that reproduces the color and the $r$ magnitude of each event; the only quantity in it that comes from the model is the fitted time of the conversion. Between the 15~days that precede the conversion and the second maximum the temperature rises by factors of 1.2 (SN~2021uvy), 1.2 (SN~2020fvm), 1.5 (SN~2019cad), 1.8 (SN~2023aew) and 1.6 (SN~2023plg), while the radius changes by factors of 0.8, 0.9, 0.7, 0.9 and 0.9; \citet{Sharma2025} noted the rise for SN~2021uvy. In SN~2022hgk, SN~2005bf and SN~2021pkd, which convert about 30~days after the explosion while their photospheres are still moving out, the radius grows by factors of 1.7, 1.7 and 2.0, and the temperature changes by factors of 1.0, 0.9 and 0.7. SN~2022xxf shows the largest rise in temperature, a factor of 2.2, at the epochs where its spectra show interaction. In SN~2021uvy and SN~2019cad part of the rise in temperature precedes the fitted conversion, by 10 to 23 and by 4 to 11~days; the luminosity does not rise at those epochs, so the bluer color there reflects a smaller blackbody radius and not stronger heating. Because the luminosity is built from this temperature, the bluer color accounts for part of the rise in luminosity at the second peak: about a third in SN~2021uvy, half in SN~2020fvm and two thirds in SN~2022xxf, and none in SN~2023aew. The temperatures rest on two bands and on six-day bins, and the early colors of SN~2019cad are not those of a thermal photosphere, since its blackbody radius exceeds $v_{\rm ej}t$ until about day 20.

\section{The nickel mass required by the second peak} \label{app:ni}

To estimate the nickel that a second peak would need if it were radioactive, we place a mass of nickel in the outer ejecta, with a diffusion time shortened by a factor between 0.05 and 1, and a second mass at the center, with the full diffusion time, evolve each with Equation~(\ref{eq:arnett}) and sum them; both leak $\gamma$-rays with an opacity of 0.03~cm$^2$~g$^{-1}$, and there is no engine. The ejecta mass is allowed up to $40\,\msun$, and the two nickel masses cannot together exceed it. A one-zone solution is not suited to predicting the shape of such a light curve, which layered calculations treat properly \citep{Orellana2022,Gutierrez2021}, and we use it only for the mass: the inner nickel mass is set by the luminosity of the second peak and agrees with the estimate obtained by equating the radioactive heating rate at the second maximum to the luminosity. The results are 0.25 to $0.32\,\msun$ for SN~2022hgk and SN~2019cad, about $1\,\msun$ for SN~2023aew, and $3.4\,\msun$ for SN~2021uvy with the ejecta mass at its upper limit; for SN~2020fvm the fit converts the entire ejecta, $27\,\msun$, to nickel and still falls short, and equating the heating rate to the luminosity of the second peak gives about $50\,\msun$.

\section{The quark core and the mass of the NS} \label{app:core}
\setcounter{equation}{0}

This Appendix derives the relations quoted in Section~\ref{sec:qcd8} and reports a test of them. A threshold in central density is a threshold in central pressure, and it also sets the size of the quark core, which relates the field of the QCD magnetar to the mass of the NS. In the HS the quark core extends from the center to the radius at which the pressure has fallen to $P_{\rm dec}$, the pressure at which the two phases coexist. Close to the center of a relativistic star the pressure falls as
\begin{equation}
P(r)=P_{\rm c}-\frac{2\pi G}{3}\left(\rho_{\rm c}+\frac{P_{\rm c}}{c^2}\right)\left(\rho_{\rm c}+\frac{3P_{\rm c}}{c^2}\right)r^2, \label{eq:Pr}
\end{equation}
where $P_{\rm c}$ and $\rho_{\rm c}$ are the central pressure and mass-energy density; in this Appendix they are those of the HS. Setting $P(r_{\rm c})=P_{\rm dec}$ gives the radius of a small core,
\begin{eqnarray}
r_{\rm c}&\simeq&r_0\left(\frac{P_{\rm c}-P_{\rm dec}}{P_{\rm c}}\right)^{1/2},\nonumber\\
r_0&=&\left[\frac{3P_{\rm c}}{2\pi G(\rho_{\rm c}+P_{\rm c}/c^2)(\rho_{\rm c}+3P_{\rm c}/c^2)}\right]^{1/2}, \label{eq:rc}
\end{eqnarray}
a known property of stars with a small core of a denser phase \citep{Zdunik1987,Lindblom1998}. For stars of $2\,\msun$ built with four of the equations of state parametrized by \citet{Read2009}, $r_0$ is 6.4 to 8.6~km. With Equation~(\ref{eq:bhs}), and $R_{\rm HS}=12$~km the radius of the star,
\begin{equation}
B_{\rm HS}=B_{\rm c}\left(\frac{r_{\rm c}}{R_{\rm HS}}\right)^{3}\simeq B_{\rm c}\left(\frac{r_0}{R_{\rm HS}}\right)^{3}\left(\frac{P_{\rm c}-P_{\rm dec}}{P_{\rm c}}\right)^{3/2}. \label{eq:bp}
\end{equation}

Equations~(\ref{eq:rc}) and (\ref{eq:bp}) are written in terms of the central pressure. They become relations with the mass of the NS because the central pressure rises with the mass. Let $M_{\rm dec}$ be the mass of the NS whose central pressure equals $P_{\rm dec}$, and $\Gamma_P\equiv d\ln P_{\rm c}/d\ln M_{\rm NS}$. For a star slightly more massive than $M_{\rm dec}$,
\begin{equation}
\frac{P_{\rm c}-P_{\rm dec}}{P_{\rm c}}\simeq\Gamma_P\,\frac{M_{\rm NS}-M_{\rm dec}}{M_{\rm dec}}, \label{eq:pm}
\end{equation}
and Equations~(\ref{eq:rc}) and (\ref{eq:bp}) give
\begin{eqnarray}
r_{\rm c}&\simeq&r_0\left[\Gamma_P\,\frac{M_{\rm NS}-M_{\rm dec}}{M_{\rm dec}}\right]^{1/2},\nonumber\\
B_{\rm HS}&\simeq&B_{\rm c}\left(\frac{r_0}{R_{\rm HS}}\right)^{3}\left[\Gamma_P\,\frac{M_{\rm NS}-M_{\rm dec}}{M_{\rm dec}}\right]^{3/2}. \label{eq:bm}
\end{eqnarray}
Equation~(\ref{eq:pm}) holds as written when the two phases have the same density at $P_{\rm dec}$. A denser quark phase changes the coefficient, since the star contracts when it converts, but not the proportionality between the excess of pressure and the excess of mass \citep{Lindblom1998}, so the powers of 1/2 and 3/2 remain. The slope $\Gamma_P$ is 3.5 and 6 for the equations of state MPA1 and APR4 of \citet{Read2009}, and larger for stars close to the maximum mass. A NS one percent above $M_{\rm dec}$, with $\Gamma_P=5$ and $r_0=7.5$~km, then has a core of 1.7~km and, for $B_{\rm c}=10^{17}$~G, a surface field of $2.7\times10^{14}$~G, the field of a magnetar.

\emph{Numerical checks.} We integrated the equations of stellar structure for stars of $2\,\msun$ with the piecewise-polytropic equations of state SLy, APR4, MPA1 and H4 of \citet{Read2009}. The scale $r_0$ of Equation~(\ref{eq:rc}) is 6.4, 7.1, 8.6 and 6.6~km, and the equation agrees with the integrated structure to within 3\% for pressure excesses up to 10\%. The slope $\Gamma_P$ is 3.5 (MPA1) and 6 (APR4), and 13 (SLy) and 25 (H4) for the two in which a star of $2\,\msun$ is close to the maximum mass.

If quark matter is denser than hadronic matter at $P_{\rm dec}$ by a fraction $\Delta$ of $\rho+P/c^2$, $r_0$ is smaller (by 8\% for $\Delta=0.1$), but the star contracts when it converts and the net effect is a larger core. We built HSs with a transition at the central pressure of a star of 1.9 to $2\,\msun$ and quark matter of constant sound speed, equal to $c$ or to $c/\sqrt{3}$. For $\Delta=0.1$ the core of a HS of given mass is larger than for $\Delta=0$ by 12\% to 29\%. For $\Delta=0.2$ it is larger by 30\% to a factor of 2.2 with the higher sound speed; with the lower one a stable HS of that mass exists for one of the four equations of state. For $\Delta=0.3$ one case in eight is stable. Where no stable HS exists the conversion would end in collapse, and a jump above $\Delta\simeq0.7$ makes the star unstable however small the core \citep{Seidov1971,Zdunik1987}. Equation~(\ref{eq:bm}) thus holds for a small core and a small jump, with a coefficient uncertain by a factor of a few in the field.

The core radii quoted in this paper are for $B_{\rm c}=10^{17}$~G and the convention of Equation~(\ref{eq:tns}). In the convention of our earlier papers \citep{Ouyed2026b,Ouyed2026e} they are 1.5 times smaller and the pressure, density and mass excesses 2.3 times smaller; for $B_{\rm c}=10^{18}$~G the excesses are a further 4.6 times smaller.

\emph{A test with a common core.} If the conversion is governed by a threshold, the NSs that convert late are all close to $\rho_{\rm nuc}$: at it if spin-down brought them there, and below it by up to 0.7\% (MPA1) to 5\% (H4) in pressure if they converted by nucleation. For a stiff equation of state and a universal $B_{\rm c}$, the HSs of double-peaked SNe should then have similar cores, to within 10\% to 20\% in radius, and similar surface fields, and their second peaks would differ mainly through the spin. We therefore refitted the nine events with the core radius fixed at 0.9, 1.3, 1.8 and 2.5~km in turn, that is, with HS fields of 0.4, 1.3, 3.4 and $9\times10^{14}$~G (Table~\ref{tab:core}).

\begin{table}
\caption{Fits with the same core radius imposed on all events. \label{tab:core}}
\begin{center}
\begin{tabular}{lccccc}
\hline
Event & free & 0.9 km & 1.3 km & 1.8 km & 2.5 km \\
\hline
SN 2021uvy & 32 & 33 & 41 & 41 & 51 \\
SN 2020fvm & 140 & 140 & 157 & 212 & 220 \\
SN 2022hgk & 9 & 50 & 40 & 24 & 11 \\
SN 2019cad & 9 & 28 & 24 & 19 & 12 \\
SN 2023aew & 63 & 882 & 544 & 230 & 70 \\
SN 2022xxf & 25 & 28 & 27 & 25 & 25 \\
SN 2005bf & 9 & 76 & 54 & 29 & 12 \\
SN 2021pkd & 3 & 3 & 4 & 3 & 3 \\
SN 2023plg & 5 & 45 & 23 & 9 & 6 \\
\hline
All nine & 296 & 1286 & 914 & 592 & 410 \\
\hline
\end{tabular}
\end{center}
\tablecomments{Entries are $\chi^2$ of the luminosity fits; ``free'' is the fit of Table~\ref{tab:results}, in which each event has its own core radius. $\tqn$ is a free parameter in all cases. Seven starting points were used for each entry, against 21 for the free fits, so the entries are upper limits to the minimum $\chi^2$.}
\end{table}

No single core radius is acceptable for all nine events. By the criterion of Table~\ref{tab:results}, SN~2020fvm accepts only the smallest core and SN~2021uvy cores up to 1.8~km, while SN~2022hgk, SN~2019cad, SN~2023aew and SN~2005bf accept only the largest and SN~2023plg the two largest; SN~2022xxf and SN~2021pkd accept any. The summed $\chi^2$ is 410 at best, against 296 when each event has its own core. In this model four of the seven fainter events thus need HSs with surface fields about 3 to 20 times those of the two luminous ones. The difference may reflect different overpressures, and hence different NS masses (Equation~(\ref{eq:bm})); a core field $B_{\rm c}$ that is not universal; or the degeneracy between field and spin in the one-zone fits (Section~\ref{sec:limits}). The light curves do not decide between these. Equation~(\ref{eq:rc}) also neglects rotation: in a HS that spins at a few milliseconds, as in SN~2020fvm, the central pressure keeps rising as the star spins down, and the core, and with it the field, can grow during the second peak.

\section{A test of one star for both peaks} \label{app:same}

If the second peak is powered by the star that powered the first, the rotational energy that the second engine shows must equal the energy that the first star has left at the conversion, $\Ehs=\Ens/(1+\tqn/\tns)$ (Equation~(\ref{eq:phs})). The fits of Table~\ref{tab:results} impose this equality. To test it we fitted the two peaks separately. First, the luminosity points that precede $\tqn$ were fitted alone, with a NS, with a NS and nickel, and with nickel only; each acceptable fit gives the energy left at $\tqn$. Second, with that fit held fixed, the points that follow $\tqn$ were fitted by an engine switched on at $\tqn$ with a rotational energy and a spin-down time of its own, not tied to the first star. The test was run on SN~2021uvy, SN~2020fvm, SN~2005bf, SN~2021pkd and SN~2023plg, with solutions accepted within $\Delta\chi^{2}=4\max(1,\chi^{2}_{\rm min}/N)$ of the best, a narrower range than that of Table~\ref{tab:results}.

The first peak alone does not determine the star. The energy left at the conversion is uncertain by a factor of about 50 in SN~2021uvy (4 when nickel is included), 180 to 300 in SN~2005bf, 40 to 170 in SN~2021pkd and several thousand in SN~2023plg, because a first peak observed for less than one spin-down time measures the power of the star and not its energy and spin-down time separately. In SN~2005bf, SN~2021pkd and SN~2023plg nickel alone, with 0.45, 0.19 and $0.20\,\msun$, fits the first peak as well as a NS does, so in those events the first peak does not by itself show that an engine was present. The ratio of the two energies is therefore not determined in these four events. Only in SN~2020fvm are both sides constrained: nickel alone fails for its first peak ($\chi^2=540$ for 60 points, against 22 for a NS with nickel), and the second engine has $3$ to $5\times10^{51}$~erg and a spin-down time of 87 to 134~days, close to the $4.8\times10^{51}$~erg and 142~days of the HS of Table~\ref{tab:results}. The first peak alone, however, prefers a NS at the lower limit of 1~ms on the period, with 1 to $3\times10^{52}$~erg left, so the second engine has only 0.09 to 0.45 of the energy that the first-peak fits leave: fitted separately, the two halves do not meet the equality. Those first-peak fits sit at the limit of the period range, however, and the two separate engines give $\chi^2=130$ for the 133 points, against 140 for the single star of Table~\ref{tab:results}, a difference within the range accepted there. A single star is thus allowed by the full light curve but not shown by the test.

The present light curves therefore cannot decide the test. It requires an event whose first peak is too luminous for nickel and is followed for at least one spin-down time of the NS, with the rise observed, colors throughout, and a measured ejecta speed. Even then a modest mismatch could be absorbed by nickel or by circumstellar material, so that only a large one, in an event without signs of interaction, would exclude a single star; and a magnetar whose field is amplified by other means would pass the test as a conversion does (Section~\ref{sec:limitations}).

\end{document}